\documentclass[12pt]{article}
\usepackage{latexsym}
\usepackage{amsthm}
\usepackage{amsmath,amssymb,amsfonts,bm,amsbsy,bbm,mathtools,mathabx}
\usepackage{epsfig}
\usepackage{graphicx,rotating,lscape}
\usepackage{verbatim}
\usepackage{natbib}

\usepackage{makecell}

\usepackage{multirow}
\usepackage[table]{xcolor}
\usepackage{caption}

\usepackage{geometry}
\usepackage{setspace}
\usepackage{float}
\usepackage{booktabs}
\usepackage{tikz}
\usepackage{hyperref}
\usepackage{xr-hyper}
\usepackage{enumitem}
\usepackage{subcaption}
\usepackage{makecell}
\usepackage{threeparttable}

\newtheorem{Lem}{Lemma}
\newtheorem{Th}{Theorem}
\newtheorem{Cor}{Corollary}
\newtheorem{Pro}{Proposition}
\newtheorem{example}{Example}

\newtheorem{Rem}{Remark}

\definecolor{lightlightblue}{rgb}{0.85, 0.92, 1.0}
\definecolor{lightlightgreen}{rgb}{0.85, 0.95, 0.85}
\newcommand{\mincell}[1]{\colorbox{lightlightblue}{#1}}
\newcommand{\secondmincell}[1]{\colorbox{lightlightgreen}{#1}}
\def\A{{\bf A}}

\def\f{{\bf f}}

\def\I{{\bf I}}

\def\R{{\bf R}}

\def\m{{\bf m}}

\def\V{{\bf V}}

\def\X{{\bf X}}
\def\x{{\bf x}}
\def\Y{{\bf Y}}
\def\y{{\bf y}}

\def\D{{\bf D}}
\def\d{{\bf d}}

\def\Z{{\bf Z}}
\def\z{{\bf z}}

\def\R{{\bf R}}
\def\r{{\bf r}}

\def\bphi{\boldsymbol\phi}

\def\bb{{\boldsymbol\beta}}

\def\bpsi{\boldsymbol\psi}

\def\bSig{{\bf \Sigma}}
\def\bDelta{{\bf \Delta}}
\def\bGamma{{\boldsymbol\Gamma}}

\def\0{{\bf 0}}
\def\trans{^{\rm T}}

\def\wh{\widehat}
\def\wt{\widetilde}
\def\wc{\widecheck}
\def\wb{\widebar}

\def\mN{\mathcal{N}}

\def\var{\hbox{var}}
\def\cov{\hbox{cov}}

\def\opt{_{\rm opt}}

\def\n{\nonumber}

\def\argzero{\mbox{argzero}}

\def\tr{\mbox{tr}}

\def\log{{\rm log}}

\def\squarebox#1{\hbox to #1{\hfill\vbox to #1{\vfill}}}

\def\bse{\begin{eqnarray*}}
\def\ese{\end{eqnarray*}}
\def\be{\begin{eqnarray}}
\def\ee{\end{eqnarray}}
\def\bsq{\begin{equation*}}
\def\esq{\end{equation*}}
\def\bq{\begin{equation}}
\def\eq{\end{equation}}

\def\sumi{\sum_{i=1}^n}

\def\sumIP1{\sum_{i=1, i\in P_1}^N}
\def\sumJ{\sum_{j=n+1}^{n+N}}

\def\sumia{\sum_{i=1}^{n_1}}
\def\sumib{\sum_{i=n_1+1}^n}
\def\sumIa{\sum_{i=n+1}^{n+N_1}}

\def\sumja{\sum_{j=1}^{n_1}}

\def\sumJa{\sum_{j=n+1}^{n+N_1}}
\def\sumJb{\sum_{j=n+N_1+1}^{n+N}}

\def\boxit#1{\vbox{\hrule\hbox{\vrule\kern6pt\vbox{\kern6pt#1\kern6pt}\kern6pt\vrule}\hrule}}

\definecolor{mygreen}{RGB}{34, 139, 34} 

\usepackage{tikz}
  \usetikzlibrary{positioning,shapes.geometric}

\makeatletter
\newcommand*{\ind}{%
\mathbin{%
\mathpalette{\@ind}{}%
}%
}
\newcommand*{\nind}{%
\mathbin{
\mathpalette{\@ind}{\not}
}%
}
\newcommand*{\@ind}[2]{%
\sbox0{$#1\perp\m@th$}
\sbox2{$#1=$}
\sbox4{$#1\vcenter{}$}
\rlap{\copy0}
\dimen@=\dimexpr\ht2-\ht4-.2pt\relax
\kern\dimen@
{#2}%
\kern\dimen@
\copy0 
}
\makeatother

\allowdisplaybreaks

\begin{document}

\title{A Rate-Adaptive Estimator using External Data}

\author{
Yin Tang \thanks{Dr. Bing Zhang Department of Statistics, University
  of Kentucky, Lexington, KY 40536, USA; e-mail:
  \texttt{yin.tang@uky.edu}.}~~~~~
Xingyu Yan \thanks{School of Mathematical and Statistics, Jiangsu Normal University, Xuzhou, 221009, China; e-mail: \texttt{yan@jsnu.edu.cn}. }~~~~~
Yanyuan Ma\thanks{Department of Statistics, Pennsylvania State University,
        University Park, PA 16802, USA; e-mail: \texttt{yzm63@psu.edu}.}
}

\maketitle

\begin{abstract}
In many statistical applications, the available data are limited, but
additional data that share similar underlying structures may be
available from external sources. A variety of methods, including
transfer learning and prediction-powered inference, have been
developed to exploit such similarities to improve estimation
efficiency while maintaining consistency. In this paper, we pursue a
more ambitious goal: to improve not only estimation efficiency but
also the convergence rate. We show that this can be achieved by
combining estimators constructed from internal and external data
through an unconventional weighting scheme. The resulting estimator,
termed the Rate-Adaptive Estimator via External Data (RAVE), adapts
its convergence rate to the quality of the external information,
achieving faster convergence when the external information is
sufficiently accurate while preserving consistency. 
Simulation studies support our theoretical findings.
Two real-data  applications  further  illustrate the
competitive performance of RAVE.

\end{abstract}

{\bf Key Words:}
	External data;
	Influence function; 
	Weighting;
	Rate-adaptive estimator

\setcounter{equation}{0}

\section{Introduction}\label{sec:intro}

Parameter estimation is a common task in statistical
research. When the sample size of an internal study is small,
the resulting estimators may exhibit substantial variability,
leading to poor performance in subsequent analyses. In many
applications, additional data may be available from external
sources, although their quality may be limited. Various
methods have been developed to leverage such external data to
improve estimation performance, including the recently
proposed prediction-powered inference (PPI) approach
\citep{ppi,ppi++}.
        
PPI combines the observed responses from the internal study with generated responses associated with the external observations, using a correction based on the internal data to retain consistency even when the generator is imperfect. The cross-PPI approach of \cite{crossppi} extends this idea to situations in which an independent generator is not available and cross-prediction is used instead. A central attraction of these methods is that they can exploit external information without requiring the generated responses to be correct.

The PPI literature has focused on improving estimation
efficiency. PPI++ \citep{ppi++} introduces a tuning weight to regulate
the contribution of the generated responses. More general weighting
strategies have been studied by \cite{miao2025assumption} and
\cite{gan2024prediction}, while \cite{gronsbell2026look} connects PPI
to augmented inverse probability weighting \citep{robins1994} and uses
the weighting ideas of \cite{chen2002unified} to develop efficiency
guarantees. Semiparametric analyses are provided by
\cite{zhao2025,ppilei2025}, and the recalibrated PPI approach of
\cite{ji2025predictions} seeks further efficiency improvements through
a different construction of the external-data loss. Other developments
address bootstrap inference \citep{zrnic2025note}, stratification
\citep{fisch2024stratified}, multiple generators \citep{shan2025sada},
nonuniform sampling and imputed features \citep{kluger2025prediction},
and applications including clinical trials and model evaluation
\citep{poulet2025prediction,autoeval,broska2025mixed}. Related work on
dynamic borrowing from external data includes \cite{tarima2025large}.
Recently, \cite{mani2026nonasymptotic} further conduct some
non-asymptotic analysis on the PPI++ method. These contributions
demonstrate the value of external information, particularly for
reducing estimation variability while maintaining consistency. 

Nevertheless, a reduction in asymptotic variance is different from an
improvement in convergence rate. The convergence rate remains
$n^{-1/2}$ for PPI methods, where $n$ is the size of the internal study, even when the external sample size $N$ is much larger than $n$. This raises a natural question: can the external data be used not merely to reduce variability, but to construct an estimator that converges faster when the generated responses are sufficiently informative, without sacrificing the usual convergence rate when they are unreliable?

To address this question, we distinguish two estimators. The first is a consistent estimator based on the observed internal responses, possibly supplemented by external information through a PPI-type construction. Its convergence rate is governed by the internal sample size. The second is constructed using the external observations and their generated responses alone. Because the external sample is much larger, the second estimator can have much smaller sampling variability. Its limitation is potential bias: it generally converges to a population parameter determined by the generator, which need not equal the parameter of interest. Thus, the usefulness of the external-data estimator depends not simply on the apparent predictive quality of the generator, but on how close its induced population parameter is to the target parameter.

We propose the Rate-Adaptive Estimator via External Data (RAVE) to combine the strengths of these two estimators. RAVE uses a data-dependent weight to balance the consistent estimator against the external-data estimator. Although weighted combinations are familiar, the weight proposed here has an unusual construction designed to distinguish situations in which the external-data estimator can be trusted from those in which its bias is consequential. When the generator-induced parameter is sufficiently close to the target, RAVE can take advantage of the much larger external sample and achieve a convergence rate faster than $n^{-1/2}$. When the generator is sufficiently unreliable, the procedure instead retains the conventional $n^{-1/2}$ rate. Throughout, the observed internal responses are used as observed; the method does not replace them with generated responses.

Our theoretical analysis establishes the convergence properties of
RAVE under different levels of accuracy of the external
information. In particular, we identify conditions under which RAVE
achieves a convergence rate faster than the conventional $n^{-1/2}$
rate, as well as conditions under which it retains the standard
rate. These results demonstrate that appropriately combining internal
and external information can lead to improvements beyond the variance
reduction typically pursued by existing PPI methods. Numerical studies
further illustrate the rate-adaptive behavior of the proposed
estimator and its finite-sample performance. 

The remainder of the paper is organized as follows. Section
\ref{sec:method} introduces the problem setting, reviews the relevant
PPI construction, and develops some asymptotic analyses under different generators.
Section \ref{sec:RAVE} introduces the proposed RAVE approach and details
the construction of its weight.
Section
\ref{sec:theory} establishes the theoretical properties of RAVE across
different regimes of generator reliability. Section \ref{sec:num} and
\ref{sec:real} present numerical investigations, and Section \ref{sec:dis} discusses the implications and limitations of the approach. Technical derivations are collected in the 
Supplementary Material.

\section{Problem Setting and Basic Estimators}\label{sec:method}

\subsection{Basic Problem and PPI-Based Estimators}\label{sec:ppi}

Let the internal study data be $(\X_i, \Y_i), i=1, \dots, n$, independent and
identically distributed (iid),  and the external data be
$\X_j, j=n+1, \dots, n+N$, iid. Both are random observations from the same population. Assume $N$ 
is much larger than $n$, in that $N/n\to\infty$. Assume we are given a
pre-trained generator $\f(\X,\Z)$. Here, $\Z$ is a
random component independent of $\X, Y$ that allows the generator
output to be random, which 
is often the case in current large language model output. When the generator is deterministic, we can simply drop $\Z$ and
write the generator as $\f(\X)$. 
We want to estimate a true parameter
$\bb_0$, for example, $\bb_0=E(Y)$, 
$\bb_0$ that maximizes/minimizes $E\{l(\X,Y,\bb)\}$ for some given function
$l(\cdot)$, 
or $\bb_0$ that solves
$E\{\m(\X,Y,\bb)\}=\0$ for some given function $\m$.
Note that \cite{ppi,ppi++} focus on the first two settings in their
development of PPI. The first setting can readily be written
in the form of the last one, whereas for the second setting, based on
\cite{ppi,ppi++}, $l(\x,y,\bb)$ is the loss function and $\bb_0$
minimizes the population loss function. However, their theoretical
justifications are based on the gradient of $l$ with respect to $\bb$
since $\bb_0$ solves the equation $E\{\nabla_{\bb}l(\X,Y,\bb)\}=\0$,
which can also be viewed as the last 
setting.  Overall, the last setting is the most general; hence,
we work with the last setting in this section.

Because we do not observe the $\Y_j$ observations for $j=n+1, \dots,
n+N$, and we are uncertain whether the generator $\f(\cdot)$ is of sufficiently high
quality for us to treat $\f(\X_j,\Z_j)$ as a good replacement for
$\Y_j$, a safe option is to simply ignore the external data, which
leads to the basic estimator. Specifically, the 
basic estimator simply solves the sample version based on the complete data,
i.e., set
\bse
\wh\bb(\0)=\argzero_\bb n^{-1}\sumi \m(\X_i,\Y_i,\bb)
\ese
to form an estimator for $\bb_0$.

Various PPI methods have been proposed to further incorporate
the $\X_j, \f(\X_j,\Z_j), j=n+1, \dots, n+N$ data to improve over
$\wh\bb(\0)$, while taking into account the potentially poor quality of
such data. Specifically, the basic PPI considers
\be\label{eq:bb-I}
&\wh\bb(\I)=\argzero_\bb & n^{-1}\sumi \m(\X_i,\Y_i,\bb) \\
&&+ \left[N^{-1}\sumJ \m\{\X_j,\f(\X_j, \Z_j),\bb\}
-n^{-1}\sumi \m\{\X_i, \f(\X_i, \Z_i),\bb\} \right].\n
\ee
This leads to a new estimator that may yield
$\var\{\wh\bb(\I)\}<\var\{\wh\bb(\0)\}$ although this is not guaranteed.
Indeed, when the generator $\f(\X,\Z)$ is not a good candidate to
replace $Y$,  the estimation variability may increase.
This is the same as in
the missing response treatment, in that the model $Y\mid\X$ will not
affect the consistency, but could affect the efficiency. Indeed, PPI
is a special case of missing response when the missingness is
completely at random.

In \cite{ppi}, the PPI estimator \eqref{eq:bb-I} is written in the
following equivalent form: 
\bse
&\wh\bb(\I)=\argzero_\bb & N^{-1}\sumJ \m\{\X_j,\f(\X_j, \Z_j),\bb\} \\
&&+ n^{-1}\sumi \left[ \m(\X_i,\Y_i,\bb)
- \m\{\X_i, \f(\X_i, \Z_i),\bb\} \right],
\ese
where the first part is called ``prediction-based gradient'' and the
second part is called ``rectifier''. Note that the first part involves
the terminology ``gradient'' because $\m = \nabla_\bb l$ under their
framework of minimizing $l$. Also, according to \cite{ppi}, the
rectifier is interpreted as a measure of the error of the generator
$\f$, since when $\f(\X,\Z) = \Y$ holds, the rectifier will vanish. 
To ensure guaranteed improved estimation efficiency, the natural
practice is to include an additional matrix parameter $\bGamma$ to
define 
\bse
&\wh\bb(\bGamma)=\argzero_\bb& n^{-1}\sumi \m(\X_i,\Y_i,\bb) \\
&&+\bGamma\left[N^{-1}\sumJ \m\{\X_j,\f(\X_j,\Z_j),\bb\}
-n^{-1}\sumi \m\{\X_i, \f(\X_i,\Z_i),\bb\}\right].
\ese
It can be shown that the optimal choice of $\bGamma$ is
$\bGamma\opt=\V_{12}\V_2^{-1}\pi_n$, which leads to the optimal
asymptotic variance of $\wh\bb(\bGamma)$ being
$\A_y\left(\V_1-\V_{12}\V_2^{-1}\V_{12}\trans\pi_n
\right)\A_y\trans$, where 
\bse
&&\V_1\equiv\var\{\m(\X,\Y,\bb_0)\}, \quad 
\V_2\equiv\var[\m\{\X,\f(\X,\Z),\bb_0\}], \\
&&\V_{12}\equiv\cov[\m(\X,\Y,\bb_0),
\m\{\X,\f(\X,\Z),\bb_0\}], \\
&&\A_y=[E\{\partial\m(\X,\Y,\bb)/\partial\bb\trans\}|_{\bb=\bb_0}]^{-1}, \quad
\pi_n\equiv N/(n+N).
\ese
Note that the two basic estimators $\wh\bb(\0), \wh\bb(\I)$
correspond to setting $\bGamma=\0$ and $\bGamma=\I$. 
Because these results are not the main content of the paper,
we provide the detailed derivation of the above results in Section
\ref{sec:detail} in the 
Supplementary Material. 

From the above analysis, we observe that 
even when there is improvement due to the availability of the external
observations $\X_j, \f(\X_j, \Z_j), j=n+1, \dots, n+N$, the improvement
is only in terms of decreasing the estimation variance, it does not accelerate the convergence
rate, which is always $n^{-1/2}$.
Indeed, at any $\bGamma$, 
we always
have the result
\bse
n^{1/2}\{\wh\bb(\bGamma)-\bb_0\}
&=&n^{-1/2}\sumi[\bphi(\X_i,\Y_i,\bb_0) -\bpsi_\bGamma\{\X_i,\f(\X_i,\Z_i),\bb_0\}]\\
&&+ (n/N)^{1/2}N^{-1/2}\sumJ\bpsi_\bGamma\{\X_j,\f(\X_j,\Z_j),\bb_0\} +o_p(1),
\ese
where
\bse
\bphi(\x,\y,\bb)&=&-[E\{\partial\m(\X,\Y,\bb)/\partial\bb\trans\}]^{-1}\m(\x,\y,\bb),\\
\bpsi_\bGamma\{\x,\f(\x,\z),\bb\}&=&-  [E\{\partial\m(\X,\Y,\bb)/\partial\bb\trans\}]^{-1}\bGamma \m\{\x, \f(\x,\z),\bb\},
\ese
hence $\wh\bb(\bGamma)-\bb_0=O_p(n^{-1/2})$ regardless of $N$
for any $\bGamma$, except for the extreme case where $\bGamma
  \m\{\X, \f(\X,\Z),\bb_0\} = \m(\X,\Y,\bb_0)$ holds, which
    happens with probability zero  since $\Y\ne\f(\X,\Z)$ in general.

\subsection{Asymptotic Analyses under Different Generators}
For convenience, we write a generic estimator mentioned in Section
\ref{sec:ppi} as $\wh\bb$, which may be
$\wh\bb(\0), \wh\bb(\I), \wh\bb(\bGamma)$.
The key feature of $\wh\bb$ is its potential ability to incorporate the
generator $\f$, regardless of whether
it is a good or bad one. The price paid is the non-improvable
$n^{-1/2}$ convergence rate for the resulting estimator. 

More specifically, let
$\wh\bb$ be a PPI-type estimator of $\bb_0$ based on the 
internal study data $(\X_i, \Y_i), i=1, \dots, n$ and
possibly also the external data $\{\X_j, \f(\X_j, \Z_j)\}, j=n+1,
\dots, n+N$. 
Suppose that $\bphi(\x, y, \bb_0)$ is the influence function of
$\wh\bb$, then we can obtain
\be\label{eq:inf1}
n^{1/2} (\wh\bb - \bb_0) = n^{-1/2} \sumi \bphi (\X_i, \Y_i, \bb_0) + o_p(1).
\ee
Note that although the construction of the PPI estimator $\wh\bb$ may
have incorporated the external data, the influence function of $\wh\bb$ is always of the
form given in \eqref{eq:inf1}.

On the other hand, we can use the external data 
$\{\X_j, \f(\X_j, \Z_j)\}, j=n+1, \dots,
n+N$ alone to form an estimator for $\bb_0$, for example, simply by
solving
\bse
N^{-1}\sumJ\m\{\X_j, \f(\X_j, \Z_j),\bb\}=\0.
\ese
Denote the estimator $\wt\bb$. Of course, $\wt\bb$ may not be a
consistent estimator of $\bb_0$, instead of converging to $\bb_0$, it
may converge to a different value, say $\bb^*$.  
We write the corresponding influence function of $\wt\bb$ 
as $\bpsi\{\x, \f(\x), \bb^*\}$, then
\bse
N^{1/2} (\wt\bb - \bb^*) = N^{-1/2} \sumJ \bpsi \{\X_j, \f(\X_j,\Z_j),
\bb^*\} + o_p(1). 
\ese 
Note that $\wt\bb - \bb^* = O_p(N^{-1/2})$.

If $\f(\cdot)$ is a good generator in the sense that $\bb^* = \bb_0$,
then we can utilize $\wt\bb$  
as our preferred estimator for $\bb_0$, because  we have $\wt\bb - \bb_0 =
O_p(N^{-1/2})$, which is generally much smaller than
$\wh\bb-\bb_0=O_p(n^{-1/2})$. 
On the other hand, if $\f(\cdot)$ is a poor generator, which leads to
large difference between
$\bb^*$ and $\bb_0$, then $\wt\bb$ will be a poor estimator of
$\bb_0$ due to its large bias $\bb^* - \bb_0$. 
In this case, between $\wh\bb$ and $\wt\bb$, we would still prefer
$\wh\bb$, because of its consistency property despite 
its larger variability.

\begin{Rem}\label{rem:good-gen}
Note that the usefulness of a generator $\f$ for parameter estimation
does not necessarily depend on its prediction accuracy. In our
framework, we measure its usefulness primarily by the distance between
its induced parameter $\bb^*$ and the true parameter $\bb_0$. This
differs from the PPI++ framework \citep{ppi++} where the efficiency
gain is governed by the covariance structure of the estimating
functions evaluated at the observed and generated responses. An
example in Section \ref{sec:ex-gen} illustrates that a generator with
poor prediction accuracy, even one that provides no efficiency
improvement in the PPI++ framework, can still induce $\bb^*=\bb_0$ and
hence be useful for improving the convergence rate in our framework. 
\end{Rem}

\section{Construction of RAVE}\label{sec:RAVE}

\subsection{Weighting Idea}

To take advantage of both estimators, it is then natural to
consider an averaged estimator
$
\wc\bb=(1- W)\wh\bb+ W\wt\bb,
$
where the weight $W$ is chosen in such a way so that
it may offer us an
estimator that simultaneously retains the convergence property of
$\wh\bb$ when $\f(\cdot)$ has poor performance, and
achieves the fast convergence rate of $\wt\bb$ when $\f(\cdot)$ is well
behaved. 

This turns out feasible, as we will develop below. 
To simplify the technical treatment, we adopt a familiar data
splitting strategy.
Thus, we may consider 
\bse
\wc\bb=(1- W)\wh\bb_2+ W\wt\bb_2,
\ese
where we use the first $n_1$ internal study data and the first $N_1$
external data together to compute an estimator of a suitable weight
$W$,  
use the second $n_2$ internal study data and possibly in combination with the second $N_2$
external data to compute $\wh\bb_2$, and use the second $N_2$ external
data alone to compute $\wt\bb_2$.
In the process of forming the weight $W$, we also need the
estimators $\wh\bb_1$ and $\wt\bb_1$, constructed the same way as
$\wh\bb_2$ and $\wt\bb_2$, but rely on the first half of the data,
i.e., the first $n_1$ observations of the internal study data and the first
$N_1$ observations of the external data. 
For simplicity, we assume $n_1=n_2=n/2$ and $N_1=N_2=N/2$, without
considering the rounding error if $n$ or $N$ is odd.
Recall that $\bphi$ is the influence function of $\wh\bb_1, \wh\bb_2$, and
$\bpsi$ is the influence function of $\wt\bb_1, \wt\bb_2$.
Thus, we have
\be\label{eq:bb-decomp}
&& n_1^{1/2}( \wh\bb_1 - \bb_0 ) = \d_{n_1} +\r_{n_1} ,\quad
N_1^{1/2}(\wt\bb_1-\bb^*)
=\D_{N_1}+\R_{N_1},\n\\
&& n_2^{1/2}( \wh\bb_2 - \bb_0 ) = \d_{n_2} +\r_{n_2} ,\quad
N_2^{1/2}(\wt\bb_2-\bb^*)
=\D_{N_2}+\R_{N_2},
\ee
where
\be\label{eq:phi-psi}
&& \d_{n_1} = n_1^{-1/2} \sumia \bphi(\X_i,\Y_i,\bb_0), \quad \D_{N_1} = N_1^{-1/2}\sumJa \bpsi\{\X_j,\f(\X_j,\Z_j),\bb^*\}, \n\\
&&\d_{n_2} = n_2^{-1/2} \sumib \bphi(\X_i,\Y_i,\bb_0), \quad \D_{N_2} = N_2^{-1/2}\sumJb \bpsi\{\X_j,\f(\X_j,\Z_j),\bb^*\},
\ee
and $\r_{n_1} = o_p(1)$, $\R_{N_1} = o_p(1)$, $\r_{n_2} = o_p(1)$, $\R_{N_2} = o_p(1)$.

\subsection{Weight Construction}

The central issue is to find a suitable weight  $W\in[0,1]$.
Suppose that $\bb^* - \bb_0 = h \bDelta$ where $h\ge0$ and $\| \bDelta
\| =1$. Our goal is to construct $W$ such that
$\wc\bb$ estimates $\bb_0$ as accurately as possible. Here we use the mean squared error (MSE)
$E ( \| \wc\bb - \bb_0 \|^2 )$ as the criterion. 

The next proposition gives the optimal choice of $W$ so that the asymptotic MSE reaches its minimum value.
\begin{Pro}\label{prop:W0}
    The limit of $E ( \| \wc\bb - \bb_0 \|^2 )$ reaches its minimum if 
\be\label{eq:W0}
W
= \frac{ \tr [ \var \{  \bphi(\X,\Y,\bb_0)\} ] }{ \tr [ \var \{  \bphi(\X,\Y,\bb_0)\} ]  + (n_2/N_2)  \tr ( \var [  \bpsi\{\X,\f(\X,\Z),\bb^*\} ] ) + n_2 h^2}
\ee
with probability 1.
\end{Pro}

The form of $W$ in \eqref{eq:W0} naturally leads to the idea of
replacing all the unknown quantities in \eqref{eq:W0} by
their estimated version. However, this does not work out well because the
replacement of $h$ by  $\wh h = \| \wh\bb_1 - \wt\bb_1\|$ will cause
serious issues. Indeed, $W$ needs to work
simultaneously for different ranges of $h$, but the estimation
error $\wh h-h$  is always of order $n^{-1/2}$, which will overwhelm the true $h$ value when $h$ is much
smaller than $n^{-1/2}$. We summarize the properties
of $\wh h$ in
different scenarios in Lemma \ref{lem:1}.
\begin{Lem}\label{lem:1}
	Suppose that $E\|\bphi(\X,\Y,\bb_0)\|^2<\infty$ and $E\|\bpsi\{\X,\f(\X,\Z),\bb^*\}\|^2<\infty$. Then, 
	\begin{enumerate}
		\item in the case of $h\preceq n^{-1/2}$, we have $\wh h=\|\wh\bb_1-\wt\bb_1\| \asymp_p n^{-1/2}$,
		\item in the case of $h\succ n^{-1/2}$, we have $\wh h=\|\wh\bb_1-\wt\bb_1\| \asymp_p h$.
	\end{enumerate}
	In both cases, we have $\wh h\succeq_p h$.
\end{Lem}

Nevertheless, the form in \eqref{eq:W0} still provides a general
guideline on how to construct $W$, although more careful analysis is needed
to finally find a suitable construction of $W$.
Below, 
for notational brevity, we replace $n_2h^2$ by a parameter
$\tau$ and evaluate how the performance of $\wc\bb-\bb_0$ is affected
by $\tau$.

\subsection{Crude Order Analysis of $\tau$}\label{sec:crude}
To this end, we choose $\tau$ so
that $\tau\succeq n/N$
and set
\be\label{eq:w-hat}
\wh W_1
=\frac{ \tr [ \wh\var \{  \bphi(\X,\Y,\bb_0)\} ] }{  \tr [\wh\var
	\{  \bphi(\X,\Y,\bb_0)\} ]+ (n_2/N_2)   \tr ( \wh\var [
	\bpsi\{\X,\f(\X,\Z),\bb^*\} ] ) + \tau},
\ee
where both variances are estimated based on
the first half data, i.e., the observations 1 to $n_1$ in the internal study
data and the observations $n+1$ to $n+N_1$ in the external data. 
Specifically, at any $\bb$, we set
\bse
\wh\var  \{  \bphi(\X,\Y,\bb)\} 
&=& \frac{1}{2n_1^2} \sumia \sumja \{ \bphi(\X_i, \Y_i,\bb) -
\bphi(\X_j, \Y_j,\bb) \}^{\otimes2}, \\
\wh\var  \{  \bpsi(\X,Y,\bb)\} 
&=& \frac{1}{2N_1^2} \sumIa \sumJa [\bpsi\{\X_i,\f(\X_i,\Z_i),\bb\}- \bpsi\{\X_j,\f(\X_j,\Z_j),\bb \}^{\otimes2}.
\ese
We set 
\be\label{eq:bb-c}
\wc\bb=(1- \wh W_1)\wh\bb_2+ \wh W_1 \wt\bb_2.
\ee
By \eqref{eq:w-hat}, we have
\be\label{eq:w-hat-ord}
\wh W_1 \asymp_p \frac{1}{1+n/N+\tau}\asymp_p\frac{1}{1+\tau},
\ee
Note that, when conducting the order analysis, we do not differentiate among the group $n$, $n_1$, $n_2$ or the group $N$, $N_1$, $N_2$, because each group gives the same order. We get
\be\label{eq:bbc-bb0-1}
\wc\bb - \bb_0&=&(1-\wh W_1)(\wh\bb_2- \bb_0)+\wh W_1(\wt\bb_2- \bb_0)\n\\
&=&(1-\wh W_1)(\wh\bb_2- \bb_0)+\wh W_1(\wt\bb_2- \bb^*) + \wh W_1(\bb^*- \bb_0).
\ee
Plugging \eqref{eq:w-hat-ord} into \eqref{eq:bbc-bb0-1} gives
\be\label{eq:bbc-bb0}
\wc\bb - \bb_0
\asymp_p \frac{
	n^{-1/2}\tau+N^{-1/2}+h}{ 1+\tau}.
\ee

The result in \eqref{eq:bbc-bb0} provides a suitable choice of $\tau$
under different  situations. Specifically, 
we  show in Proposition \ref{pro:1} that we can use different
orders of $\tau$ in different situations to steer
$\wc\bb - \bb_0$ towards our desired convergence rate.
\begin{Pro}\label{pro:1}
	Suppose that $E\|\bphi(\X,\Y,\bb_0)\|^2<\infty$ and $E\|\bpsi\{\X,\f(\X,\Z),\bb^*\}\|^2<\infty$. Then, 
	\begin{enumerate}
		\item in the case of $h\preceq n^{-1/2}$, if we set $n^{1/2}N^{-1/2}\succeq\tau\succeq n/N$, then $\wc\bb - \bb_0 \asymp_p N^{-1/2}+h$.
		\item in the case of $h\succ n^{-1/2}$,  if we set $\tau\succeq n^{1/2} \wh h$, then $\wc\bb - \bb_0 \asymp_p n^{-1/2}$.
	\end{enumerate}
\end{Pro}

\subsection{Automatic Order Choice of $\tau$}

Although Proposition \ref{pro:1} provides a proper range of the choice of $\tau$
based on order analysis, it is difficult to use in practice with
finite sample sizes. 
In practice, we hope to use a unified $\tau$ in both cases, so that
this $\tau$ will automatically achieve the suitable range under the two
different cases, and $\tau$ should not depend on $h$, which is not
known in practice.  To achieve this, 
we further conduct more refined analysis to provide a data driven
choice of $\tau$. We summarize our
findings in Theorem \ref{th:rate}.

\begin{Th}\label{th:rate}
	Suppose that $E\|\bphi(\X,\Y,\bb_0)\|^2<\infty$ and $E\|\bpsi\{\X,\f(\X,\Z),\bb^*\}\|^2<\infty$.  Let
	\be\label{eq:tau}
	\wh \tau = \lambda \tau_1 + (1-\lambda) \tau_2, \quad \mbox{where} \quad \tau_1 = n^{1/2} N^{-1/2} b_n, \quad \tau_2 = n^{1/2} \wh h B_n,
	\ee
	where $b_n$ and $B_n$ are nonrandom and depend on $n$. Let $\wc\bb$ be defined by \eqref{eq:bb-c}, where $\wh W_1$ is given by \eqref{eq:w-hat}. Further let 
	\be\label{eq:lambda}
	\lambda = \frac{2}{1+e^{(n^{1/2} \wh h / a_n)^k}},
	\ee
	where $a_n$ is also nonrandom and depends on $n$, such that $a_n \to \infty$ as $n \to \infty$, and $k >0$ is fixed. Then, if we choose
	$B_n \succeq 1$ and $a_n \succeq B_n^{1/k} (N/n)^{1/(2k)} $,
	and choose $b_n$ so that $1\succeq b_n\succeq (n/N)^{1/2}$,
	then  the construction of $\tau$ will lead to
	\begin{enumerate}
		\item if $h \preceq n^{-1/2}$, then $\wc\bb - \bb_0 \asymp_p N^{-1/2}+h$;
		\item if $h \succ n^{-1/2}a_n$,  then $\wc\bb - \bb_0 \asymp_p n^{-1/2}$.
	\end{enumerate}
\end{Th}

The result in Theorem \ref{th:rate} provides us a way of choosing
$\wh\tau$, hence determining the weight $\wh W_1$. Although $\wh\tau$ is
data driven and does not rely on the true $h$, the resulting estimator
$\wc\bb$ has the same convergence order as the estimator constructed
under the unrealistic $\tau$ stated in Proposition \ref{pro:1}.

\begin{figure}[!htb]
	\centering
	\begin{minipage}{0.40\textwidth}
		\centering
		\begin{tikzpicture}[font=\small, line cap=round, line join=round]

			\def\rOne{1.0}
			\def\rTwo{2.0}
			\def\rThree{2.5}
			\def\rFour{3.3}
			
			\colorlet{cOne}{blue!40}
			\colorlet{cTwo}{blue!18}
			\colorlet{cThree}{gray!22}
			\colorlet{cFour}{blue!5}
			
			\fill[cFour]  (0,0) circle (\rFour);
			\fill[cThree] (0,0) circle (\rThree);
			\fill[cTwo]   (0,0) circle (\rTwo);
			\fill[cOne]   (0,0) circle (\rOne);
			
			\tikzset{bnd/.style={black, line width=0.8pt}}
			
			\draw[bnd] (0,0) circle (\rOne);
			\draw[bnd] (0,0) circle (\rTwo);
			\draw[bnd] (0,0) circle (\rThree);
			
			\newcommand{\CoverBoundaryLabel}[5]{%
				\def\rr{#1}\def\aa{#2}\def\ang{#3}%
				\draw[line width=1.6pt, color=#5] (0,0) ++({\rr*cos(\aa-\ang)},{\rr*sin(\aa-\ang)})
				arc (\aa-\ang:\aa+\ang:\rr);
				\node[inner sep=0pt, outer sep=0pt] at ({\rr*cos(\aa)},{\rr*sin(\aa)}) {#4};
			}
			
			\CoverBoundaryLabel{\rOne}{90}{32}{$N^{-1/2}$}{cTwo}     
			\CoverBoundaryLabel{\rTwo}{90}{15}{$n^{-1/2}$}{cThree}
			\CoverBoundaryLabel{\rThree}{90}{15}{$n^{-1/2}a_n$}{cFour}
			
			\node at (0,0) {I};
			\node at ({((\rOne+\rTwo)/2)*cos(0)},    {((\rOne+\rTwo)/2)*sin(0)})    {II};
			\node at ({((\rTwo+\rThree)/2)*cos(0)},  {((\rTwo+\rThree)/2)*sin(0)})  {III};
			\node at ({((\rThree+\rFour)/2)*cos(0)}, {((\rThree+\rFour)/2)*sin(0)}) {IV};
			
		\end{tikzpicture}
	\end{minipage}
	\hfill
	\begin{minipage}{0.58\textwidth}
		\centering
		\begin{tabular}{lll}
			\Xhline{1.5pt}
			\Gape[3.5pt]{Region} & \Gape[3.5pt]{Requirement for $h$} & \Gape[3.5pt]{$\wc\bb - \bb_0$} \\
			\hline
			\gape[t]{\rule{0pt}{12pt}}I & $h \preceq N^{-1/2}$ & $\asymp_p N^{-1/2}$\\
			II & $N^{-1/2} \prec h \preceq n^{-1/2}$ & $\asymp_p h$\\
			III & $n^{-1/2} \prec h \preceq n^{-1/2}a_n$& no rate guarantee\\
			IV & $h \succ n^{-1/2}a_n$& $\asymp_p n^{-1/2}$\\
			\Xhline{1.5pt}
		\end{tabular}
	\end{minipage}
	\caption{Different regions of $h$ and the corresponding  performances of
		$\wc\bb$.}
	\label{fig:disk}
\end{figure}

The convergence rates in different regions of $h$ are illustrated in
Figure \ref{fig:disk}. As we see, in region I, where $h \preceq
N^{-1/2}$, our estimator can achieve the convergence rate of
$N^{-1/2}$, which means we have  taken advantage of the external
data. This is significantly improved from the original $n^{-1/2}$
rate. On the other hand, in region II, the bias term $h$ will dominate
$N^{-1/2}$, but since $h \preceq n^{-1/2}$, the convergence rate $h$
is still  improved from the PPI rate $n^{-1/2}$. In region IV, the
convergence rate remains $n^{-1/2}$, indicating that when $h$ is
large, we can retain the convergence rate of PPI.
Therefore, in the above three regions, the
convergence rate either improves or preserves the original $n^{-1/2}$
rate of PPI, with strict improvement when $h \prec n^{-1/2}$. 

However, the price we pay for such improvement is that we have
no convergence rate guarantee in region III, where $n^{-1/2} \prec h
\preceq n^{-1/2} a_n$. Note that the size of this region depends on
the choice  of $a_n$, which needs to satisfy $a_n\succeq
B_n^{1/k}(N/n)^{1/(2k)}$ as stated in the condition of
Theorem \ref{th:rate}.  For example, when we choose $B_n\asymp1$ and $k\to\infty$
large, then region III can be made arbitrarily small.
We make three remarks on $B_n$ and $a_n$.

\begin{Rem}\label{rem:an-cons}
	The larger $B_n$ is,  the stronger the constraint on $a_n$
	will be,
	due to the requirement $a_n \succeq B_n^{1/k} (N/n)^{1/(2k)}$.
	Moreover, $B_n \succeq 1$ implies that 
	$a_n \succeq (N/n)^{1/(2k)}$ is the weakest possible constraint added on $a_n$,
	and we need to force $B_n \asymp 1$ if we use this constraint.
\end{Rem}

\begin{Rem}\label{rem:region}
	We exclude the $h$'s in the region $n^{-1/2} \prec h \preceq n^{-1/2} a_n$
	from cases 1 and 2 to set up a gap between the two cases.
	The smaller $a_n$ is, the smaller the exclusion region will be.
	In the best case, we can choose $B_n \asymp 1$, and $a_n$ only
	 needs to satisfy $a_n \succeq (N/n)^{1/(2k)}$. Thus, to minimize the exclusion region, we can choose $a_n \asymp
	(N/n)^{1/(2k)}$ and $B_n \asymp 1$. In this case,
	\begin{enumerate}
		\item if $h \preceq n^{-1/2}$, then $\wc\bb - \bb_0   \asymp_p N^{-1/2}+h$;
		\item if $h \succ n^{-1/2-1/(2k)}N^{1/(2k)}$,  then $\wc\bb - \bb_0   \asymp_p n^{-1/2}$.
	\end{enumerate}
\end{Rem}

\begin{Rem}\label{rem:k-special-case}
	We further examine two special cases under  $B_n \asymp 1$ and $a_n \asymp(N/n)^{1/(2k)}$.
	\begin{enumerate}
		\item If $k=1$, then the final rate is $N^{-1/2}+h$ if $h=O(n^{-1/2})$, and is $n^{-1/2}$ if $h\succ n^{-1}N^{1/2}$. Here, $a_n \asymp (n/N)^{-1/2}$. 
		\item If $k=\infty$, the final rate is $N^{-1/2}+h$ if
		$h=O(n^{-1/2})$, and is $n^{-1/2}$ if $h \succ n^{-1/2}$. Here,
		$a_n \asymp 1$. Note that as $k \to \infty$, we have
		$e^{x^k} \to \infty$ when $x>1$, and $e^{x^k} \to 1$ when
		$0<x<1$. Therefore, the corresponding $\tau$ can be simplified as  
		\bse
		\tau = n^{1/2}N^{-1/2} b_n I( n^{1/2}\wh h < a_n ) + n^{1/2} \wh h
		B_n I( n^{1/2}\wh h > a_n ), \quad \mbox{if } n^{1/2}\wh h \ne a_n.
		\ese
		This corresponds to a modification of the Hodges-Lehmann estimator of $h$ (see Example 10.1 of \cite{li2019graduate}).
	\end{enumerate}
\end{Rem}

Since the estimator $\wc\bb$ achieves different convergence rates in different regions of $h$, as shown in Figure \ref{fig:disk}, we name it Rate-Adaptive estimator Via
External data, abbreviated by RAVE.

\section{Theoretical Properties of $\wc\bb$}\label{sec:theory}

We have established that with the choice of $\wh\tau$ specified in
Theorem \ref{th:rate},  the convergence rate of $\wc\bb$ is improved
compared to $\wh\bb$
when $h \preceq n^{-1/2}$,
and does not change when $h \succ n^{-1/2}a_n$. We take a closer
look at the latter case by considering the MSE of $\wc\bb$  in the
Theorem \ref{thm:mse-h-large}. Here for simplicity, we write $\bSig_{\bphi} = \var\{  \bphi(\X,\Y,\bb_0)\}$,
$\bSig_{\bpsi} = \var [  \bpsi\{\X,\f(\X,\Z),\bb^*\} ]$, 
and $v_\phi\equiv \tr (\bSig_{\bphi}) $, 
$v_\psi\equiv  \tr ( \bSig_{\bpsi} ) $, where
$\bphi$ and $\bpsi$ are given in \eqref{eq:phi-psi}.

\begin{Th}\label{thm:mse-h-large}
	Assume $h\succ n^{-1/2}a_n$.
	Suppose that all assumptions of Theorem \ref{th:rate} hold, and apart
	from $B_n \succeq 1$, we additionally assume that there exists $B_0>0$
	such that $B_n \ge B_0$. Further assume that 
	$E\|\bphi(\X_1,\Y_1,\bb_0)\|^{4+\delta} < \infty$ for some $\delta>0$, $E\|\r_{n_1}\|^2 \to 0$ and
	$E\|\R_{N_1}\|^2 < \infty$, where $\r_{n_1}$ and $\R_{N_1}$ are given in  \eqref{eq:bb-decomp}. Then,
	\begin{enumerate}
		\item if $B_n \succ 1$, then $E ( \| \wc\bb - \bb_0 \|^2 ) = n_2^{-1} v_{\bphi} \{ 1+o(1) \}$;
		\item if $B_n \asymp 1$ and $B_n \to B$ as $n \to \infty$ for some fixed number $B>0$, then $E ( \| \wc\bb - \bb_0 \|^2 ) = n_2^{-1} ( v_{\bphi} + v_{\bphi}^2 / B^2 ) \{ 1+o(1) \}$.
	\end{enumerate}
\end{Th}

\begin{Rem}
	Regarding the assumption in Theorem \ref{thm:mse-h-large}, one
	sidenote is that the condition $E\|\r_n\|^2 \to 0$ is slightly
	stronger than $\r_n = o_p(1)$. Also, when $B_n \asymp 1$, the
	additional assumption that $B_n \to B$ ensures that the MSE
	$E(\|\wc\bb - \bb_0\|^2)$ will converge to a deterministic
	quantity. Without this condition, we could only give a bound for the
	MSE. 
\end{Rem}

\begin{Rem}
	In the boundary case $B_n \asymp 1$, which will impose the weakest constraint on $a_n$ and minimize the exclusion region (according to Remarks \ref{rem:an-cons} and \ref{rem:region}), we need to pay a price of MSE inflation. However, slightly raising the order of $B_n$ will make the inflated MSE ignorable.
\end{Rem}

Theorem \ref{thm:mse-h-large} leads to Corollary \ref{cor:1}, which
shows that the estimator 
$\wc\bb$  will not deteriorate compared to
$\wh\bb$ in terms of its asymptotic distribution properties when the
external data is not sufficiently helpful.

\begin{Cor}\label{cor:1}
	Under the assumptions in Theorem \ref{thm:mse-h-large}, if $B_n\to\infty$, then we have 
	\bse
	n_2^{1/2} (\wc\bb - \bb_0) \to N(\0, \bSig_{\bphi})
	\ese
	in distribution.
\end{Cor}

Furthermore, we can switch the roles of two parts of data, and use the
same process to construct another estimator, denoted by
$\wc\bb'$. Specifically, we have
\be\label{eq:bb-c-2}
\wc\bb' = (1- \wh W_2)\wh\bb_1+ \wh W_2 \wt\bb_1,
\ee
where $\wh\bb_1$ and $\wt\bb_1$ are calculated based on the first half
of the data, and $\wh W_2$ is calculated based on the second
half. Using the same arguments as in Theorem \ref{thm:mse-h-large} and
Corollary \ref{cor:1}, if $B_n\to\infty$, then we have 
\bse
n_1^{1/2} (\wc\bb' - \bb_0) \to N(\0, \bSig_{\bphi})
\ese
in distribution under the same assumptions as in Theorem
\ref{thm:mse-h-large} with both parts of data switched. Furthermore,
if we define $\wb\bb = (\wc\bb + \wc\bb')/2$, then we have the
following result. 
\begin{Cor}\label{cor:2}
	Under the assumptions in Theorem \ref{thm:mse-h-large}, if $B_n\to\infty$, then we have 
	\bse
	n^{1/2} (\wb\bb - \bb_0) \to N(\0, \bSig_{\bphi})
	\ese
	in distribution.
\end{Cor}

On the other hand, when the external data is sufficiently similar to
the internal study data, in that $h$ is small, we show in Theorem
\ref{thm:mse-h-small} that the MSE of $\wc\bb$ is of  larger order than
that of $\wh\bb$.

\begin{Th}\label{thm:mse-h-small}
	Assume $h\preceq n^{-1/2}$.
	Suppose that all assumptions of Theorem \ref{th:rate} hold, and further suppose that 
	$E \|  \r_{n_1} \|^l<\infty$, $E \|\bphi(\X,\Y,\bb_0)\|^l<\infty$
	for some
	$l \ge 2$,
	$E \|\bpsi\{\X,\f(\X,\Z),\bb^*\}\|^{4+\delta}<\infty$ and $E  \|
	\bphi(\X,\Y,\bb_0) - \bphi(\X',\Y',\bb_0) \|^{-4-\delta} < \infty$,
	where $(\X',\Y')$ is an independent copy of $(\X,\Y)$, for some
	$\delta>0$, as well as $E \| \R_{N_1} \|^2 < \infty$. Take a sequence
	$r_n$ such that $(N/n)^{\frac{1}{2k+2+l}} \prec r_n \preceq
	a_n$. Then, we have $E ( \| \wc\bb - \bb_0 \|^2 ) = o(r_n^{2k+2}
	N^{-1}) + O(N^{-1} + h^2)$.
\end{Th}

\begin{Rem}
	Theorem \ref{thm:mse-h-small} indicates that the MSE of $\wc\bb$ has
	an extra term of order $o(r_n^{2k+2} N^{-1})$, which  may be
	slightly larger than $N^{-1}$. The factor $r_n^{2k+2}$ is larger than
	$(N/n)^{\frac{2k+2}{2k+2+l}}$, where $l$ represents how light the
	tails of $\bphi(\X,\Y,\bb_0)$ and $\r_{n_1}$ are. When $l \to \infty$,
	which means that all moments of $\|\bphi(\X,\Y,\bb_0)\|$ and
	$\|\r_{n_1}\|$ exist, then we can take $r_n \asymp (N/n)^{\alpha}$ for
	an arbitrary $\alpha>0$, as long as $r_n \preceq a_n$
	holds. Therefore, although $r_n\to\infty$, it can diverge
	very slowly, hence $o(r_n^{2k+2} N^{-1})$ can be 
	very close to $O(N^{-1})$. 
\end{Rem}

Unfortunately, it is difficult to obtain the exact leading term of MSE
when $h$ is small. However, in the region when $h$ is much larger than
$N^{-1/2}$, we are able to provide such result as we summarize in
Corollary \ref{cor:3}.

\begin{Cor}\label{cor:3}
	Under all the assumptions in Theorem \ref{thm:mse-h-small}, if $h \succeq r_n^{k+1} N^{-1/2}$, then $E ( \| \wc\bb - \bb_0 \|^2 ) = h^2 \{ 1+o(1) \}$.
\end{Cor}

\section{Numerical Evidence}\label{sec:num}

In this section, 
we evaluate the finite-sample performance of the proposed RAVE estimator
under a range of simulation settings. In each setting,
we compare it with several state-of-the-art methods, including PPI
\citep{ppi}, PPI++ \citep{ppi++}, and PSPA \citep{miao2025assumption},
as well as two benchmark methods: a classical estimator using only
internal data (Int) and an estimator using only external data
(Ext).

\subsection{Simulation Setup}
In all simulations, the internal study dataset consists of $n=500$
observations, 
while the external dataset consists of $N=10000,15000,20000$
observations, depending on the setting.  
Each simulation setting is evaluated over $100$ replications.
For both the linear and logistic regression models, 
estimation performance 
is evaluated using the mean squared error (MSE), defined as $\operatorname{MSE}(\bb_0)=E(\|\wh\bb-\bb_0\|^2)$, where 
$\wh\bb$ denotes the estimator under consideration. 
In each simulation setting, we generate an independent internal study
sample $\{(\X_i,Y_i),  i=1,\ldots,n\}$ and an external sample
$\{(\X_j,Y_j), j=n+1,\ldots,n+N\}$,
where the responses in the latter sample are masked out. Within each
sample, all observations are iid. 
In the main text, we focus on the linear regression model in Example \ref{exa:linear}. 
The data-generating setup for the logistic regression model, along with its simulation results, is presented in
Example \ref{exa:logis} in Supplementary Material \ref{sec:app:sim} 
for brevity, as the finite-sample simulation results under logistic regression show similar patterns to those under linear regression.

\begin{example}[Linear regression setting]\label{exa:linear}
	For the internal study data, 
	the data-generating process (DGP) is
	\be\label{eq:DGP}
	Y_i = \beta_{01} X_{i1} 
	+ \beta_{02} X_{i2} 
	+ \beta_{01} X_{i1}^2 
	+ \beta_{02} X_{i2}^2 
	+ \varepsilon_i, 
	\quad 
	i=1,\ldots,n.\ee
	Here,
	the covariates are generated as $\X_i = (X_{i1}, X_{i2})\trans 
	\sim \mN(\0, \I_2)$,
	the coefficient vector associated with the linear component is
	$\bb_0=(\beta_{01},\beta_{02})\trans
	=(r\sigma_Y / \sqrt{6}, r \sigma_Y / \sqrt{6}+1)\trans$, 
	and the error term follows $\varepsilon_i \sim \mN(0, (1-r^2)\sigma_Y^2)$, where 
	$\sigma_Y=\sqrt{5}$, $r=0.7$. Our target parameter is $\bb_0$.

	The external
	data are generated from the same DGP as described above, but with $Y$ value masked out as
	we mentioned. Instead of the $Y_i$ values, the pseudo-labels
	$f(\X_i)$'s are provided, 
	where the generator $f(\cdot)$ is obtained by fitting a random forest on $5000$  independent random
	samples following the model \eqref{eq:DGP}.
	This corresponds to the identically distributed internal and external
	data, i.e. the model deviation $h=0$.
Because the generator $f(\cdot)$ is trained on a sufficiently large
sample from the same DGP, we expect its induced population parameter
$\bb^*$ to be close to $\bb_0$. 
	
	To further investigate the effect of different pseudo-label quality
	when the generative model $f$ is obtained from a deviated data structure,
	we further generate independent training samples
	from  the same DGP in \eqref{eq:DGP}, but
	with the coefficient vector $\bb_0$ replaced by $\bb_h=\bb_0+h \bDelta$
	with 
	$\bDelta = (1/\sqrt{2}, -1/\sqrt{2})\trans$. 
	We let
	$h$ take values of equally-spaced grid points between $0$ and $0.12$ with step size of $0.01$, 
	and for each $h$, we
	retrain the random forest to obtain the generator
        $f(\cdot)$. Throughout this simulation study, we use
          the imposed model deviation $h$ as a proxy to the
          parameter discrepancy $\|\bb^*-\bb_0\|$, assuming that the
          approximation error of the generator is small. 
	
	Note that, although the DGP contains nonlinear terms,
	we adopt $\m(\X,Y,\bb)=\X(Y - \beta_1 X_1
	-\beta_2 X_2)$  in all methods since $E\{\m(\X,Y,\bb_0)\} = \0$
	holds. This implies that we can construct a valid estimating equation
	to estimate $\bb_0$ based on $\m(\X,Y,\bb)$. 
\end{example}

According to Theorem \ref{th:rate}, 
our approach involves four tuning parameters. We consider two
scenarios:
Scenario I involves a fixed choice of tuning parameter values, while
Scenario II considers multiple candidate values for each tuning
parameter. In Scenario II, we run 100 independent experiments for each
combination of tuning parameters, and the MSE values are calculated
for each combination based on the 100 estimates. The specific values
of tuning parameters we choose are summarized in  Table
\ref{tab:tuning}. Note that $c_3$ is the coefficient in $a_n$; that
is, we set $a_n = c_3 B_n^{1/k} (N/n)^{1/(2k)}$.

\begin{table}[H]
	\centering
	\caption{Selection of tuning parameters.
		Scenario I denotes the fixed baseline values, whereas Scenario II corresponds to multiple candidate values. By specifying $c_3$, we set $a_n = c_3 B_n^{1/k} (N/n)^{1/(2k)}$.}\label{tab:tuning}
	\renewcommand{\arraystretch}{2} 
	\begin{tabular}{c c c} 
		\toprule[1.5pt]\textbf{Parameter} & \textbf{Scenario I} & \textbf{Scenario II} \\
		\midrule[1.0pt] 
		$B_n$ & $2$ & $\big\{2, 3, 4, 10\big\}$ \\
		$k$   & $3$ & $\big\{2, 3, 4, 10\big\}$ \\
		$c_3$ & $1$& $\big\{1, 2, 3, 4\big\}$ \\
		$b_n$ & $0.5$ & $\big\{0.3, 0.4, 0.5, 0.6\big\}$  \\
		\bottomrule[1.5pt] 
	\end{tabular}
\end{table}

\subsection{Results for Scenario I in Example \ref{exa:linear}}

We first examine the simulation results under Scenario I.
Recall that Figure \ref{fig:disk} suggests that, in theory,
RAVE should achieve a faster convergence rate
over the region
$\mathcal{I}_{\mathrm{enhance}}
=\mathrm{I}\bigcup\mathrm{II}=
\{h:h\preceq n^{-1/2}\}$.
More specifically, in Region I,
$h\preceq N^{-1/2}$,
RAVE is expected to outperform the PPI-type methods
while attaining the same convergence order as the Ext method.
In Region II,
$N^{-1/2}\prec h\preceq n^{-1/2}$,
RAVE is expected to achieve a faster convergence rate
than the PPI-type methods.
In our simulation settings, with $N=10000$, $15000$, and $20000$
and $n=500$, the corresponding boundaries
$N^{-1/2}$ of
$\mathcal{I}_{\mathrm{enhance}}$ are $0.01$, $0.008$, and $0.007$,
respectively, while the boundary $n^{-1/2}$ equals $0.045$.
Note that the above values are not exact boundaries, since in the
derivations, all boundaries are only specified in terms of rate. 
They only serve the purpose of providing an approximate range.

\begin{figure}[H]
	\centering
	\includegraphics[width=0.98\textwidth]{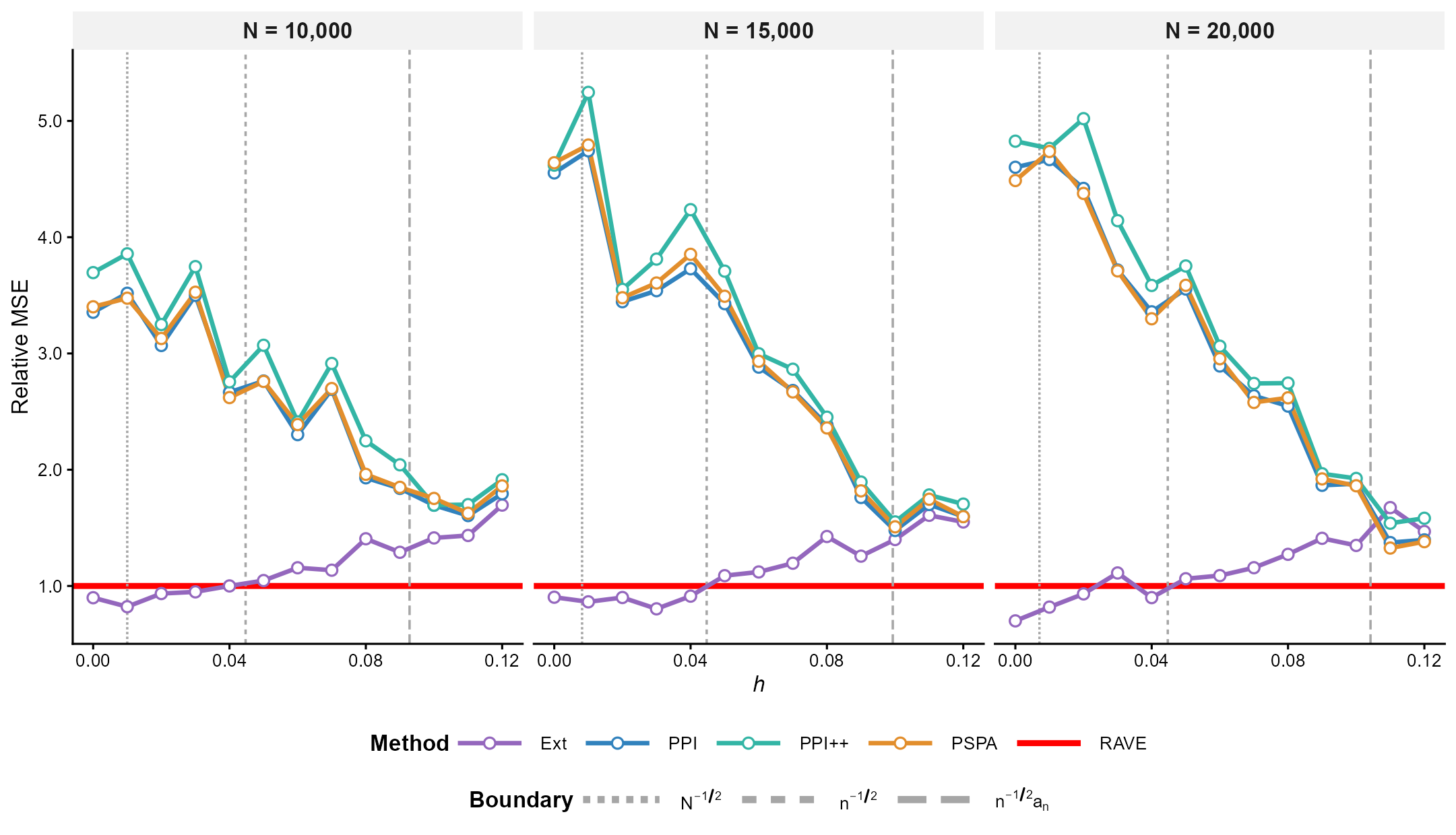}
	\caption{Relative MSE for Example \ref{exa:linear} under Scenario I, where
		$\mathrm{Relative~MSE}$
		$=
		\mathrm{MSE}(\text{competing method})/\mathrm{MSE}(\text{RAVE})$.
		A ratio greater than $1$ indicates that RAVE is superior in terms of MSE,
		whereas a ratio less than $1$ indicates that the competing method is superior.
	}\label{fig:E1:S1:b}
\end{figure}

Table \ref{tab:E1:S1:mse} provides clear empirical support for these theoretical
results.
Furthermore, Figure \ref{fig:E1:S1:b} dynamically illustrates this pattern.
The horizontal axis $h$ is divided into four regions by
$N^{-1/2}$, $n^{-1/2}$, and $n^{-1/2}a_n$; the corresponding numerical
boundaries for the considered settings are reported in Table
\ref{tab:sim:reg}, which also provides the practical values used throughout
the simulation studies.
The vertical axis shows the Relative MSE, defined as
\bse
\mathrm{Relative~MSE}
=
\frac{\mathrm{MSE}(\text{competing method})}
{\mathrm{MSE}(\text{RAVE})}.
\ese
Because the Int method relies solely on  internal study data
and performs poorly, it is omitted 
in Figure \ref{fig:E1:S1:b}.

When $h$ is relatively small, the Ext method achieves the
lowest MSE, 
which is expected because a smaller $h$ corresponds to higher
pseudo-label 
quality, an advantage that is further amplified by the large external
sample size.
Within $\mathcal{I}_{\mathrm{enhance}}$, RAVE consistently
outperforms Int, PPI, PPI++, and PSPA in terms of MSE.
It is only slightly inferior to Ext in Region I, while becoming
increasingly competitive with Ext in Region II.
This is consistent with the results in Theorem
\ref{thm:mse-h-small}, as when $h$ is very small, 
the theoretical
MSE of RAVE can be at the rate $N^{-1}$,  or slightly worse
than $N^{-1}$, while the asymptotic variance of
Ext is of order $N^{-1}$, with a bias term of order $O(h)$.
Specifically, in Region I,  
$h\preceq N^{-1/2}$,
the variance term will dominate for Ext, which is slightly faster than  RAVE. In contrast, in Region II, $N^{-1/2}\prec h\preceq n^{-1/2}$, the bias term will dominate the variance term, and with $r_n$ in Theorem \ref{thm:mse-h-small} diverging sufficiently slowly, both Ext and RAVE will have $O(h^2)$ as the leading order of the asymptotic MSE, indicating the competitive performances of our method and Ext in Region II.
As $h$ increases, however, the performance of Ext gradually
deteriorates, whereas the competing methods become more competitive.
When $h$ increases beyond $\mathcal{I}_{\mathrm{enhance}}$,
RAVE eventually outperforms Ext,
as the bias term introduced by $h$ plays a significant role in Ext.
In particular, once $h\succ n^{-1/2}$, the advantage of Ext largely
disappears, and RAVE consistently achieves lower MSEs than
the other competing methods, including in the intermediate region
$n^{-1/2}\prec h\preceq n^{-1/2}a_n$, where no theoretical rate guarantee
is available.
These results provide empirical evidence that RAVE can
improve finite-sample estimation of the target parameter across a broad
range of pseudo-label quality levels.

\subsection{Results for Scenario II in Example \ref{exa:linear}}

In this section, we evaluate the simulation results under Scenario II, which 
considers various tuning parameter settings.
Table \ref{tab:E1:S2:mse} presents the MSE superiority rates 
under 
different values of $h$. 
Recall that MSE is calculated in each combination of tuning parameters
and sample sizes based on 100 replicates, and there are in total 768
different such combinations, arising
from the four tuning parameters, each taking one of the four 
candidate values listed in Table \ref{tab:tuning}, combined with 
$N \in \{10000, 15000, 20000\}$. 
The MSE superiority rate denotes 
the proportion in these combinations under which the proposed method
achieves a  
lower MSE than the competing method; 
that is, each value in Table \ref{tab:E1:S2:mse}
represents the MSE superiority rate calculated  among a total of 768 
different combinations in Scenario II. 

Next, we explain Table \ref{tab:E1:S2:mse} column by column. 
The second column displays the superiority rate relative to the 
Int method. RAVE consistently outperforms the 
Int method across all values of $h$. This indicates that 
incorporating external data,
whether perfectly aligned or 
exhibiting a moderate shift,
enhances the estimation of the 
target parameter. Furthermore, the significantly larger sample 
size of the external data compared to the  internal study data also 
contributes to this improvement.

The third column shows the superiority rate relative to the 
Ext method. When $h$ is very small, the external data not only 
has a massive sample size but also possesses high quality. The 
Ext method fully exploits these nearly ``perfect'' pseudo-labels, 
making it almost impossible for our method to outperform  
(although, as shown in Table \ref{tab:E1:S1:mse}, our method's 
performance is not substantially worse). 
As $h$ increases, RAVE becomes increasingly competitive 
relative to
the Ext method and eventually outperforms it in most cases. This is
consistent with our theoretical analysis, since the bias of the Ext
estimator increases with $h$, whereas RAVE is designed to retain the
conventional $n^{-1/2}$ convergence rate even when $h$ is 
large.

Columns 4 to 6 present the superiority rates of our method 
relative to the PPI, PPI++, and PSPA methods, respectively. It is 
evident that our method outperforms these competitors in the vast 
majority of the cases, which can be attributed to the enhanced 
convergence rate of RAVE. 
However, as $h$ increases, the theoretical advantage of RAVE
  in terms of its convergence rate is gradually diminished. 
  Indeed, in Regions III and IV (see Figure
  \ref{fig:disk}), our theoretical results do not guarantee that RAVE
  strictly dominates the PPI-type estimators in terms of MSE. This is
  consistent with the slight performance decrease of RAVE
   for larger values of $h$ observed here, as a price paid for
   the potential rate gain in Regions I and II.

\begin{figure}[htbp]
	\centering
	\includegraphics[width=0.96\textwidth]{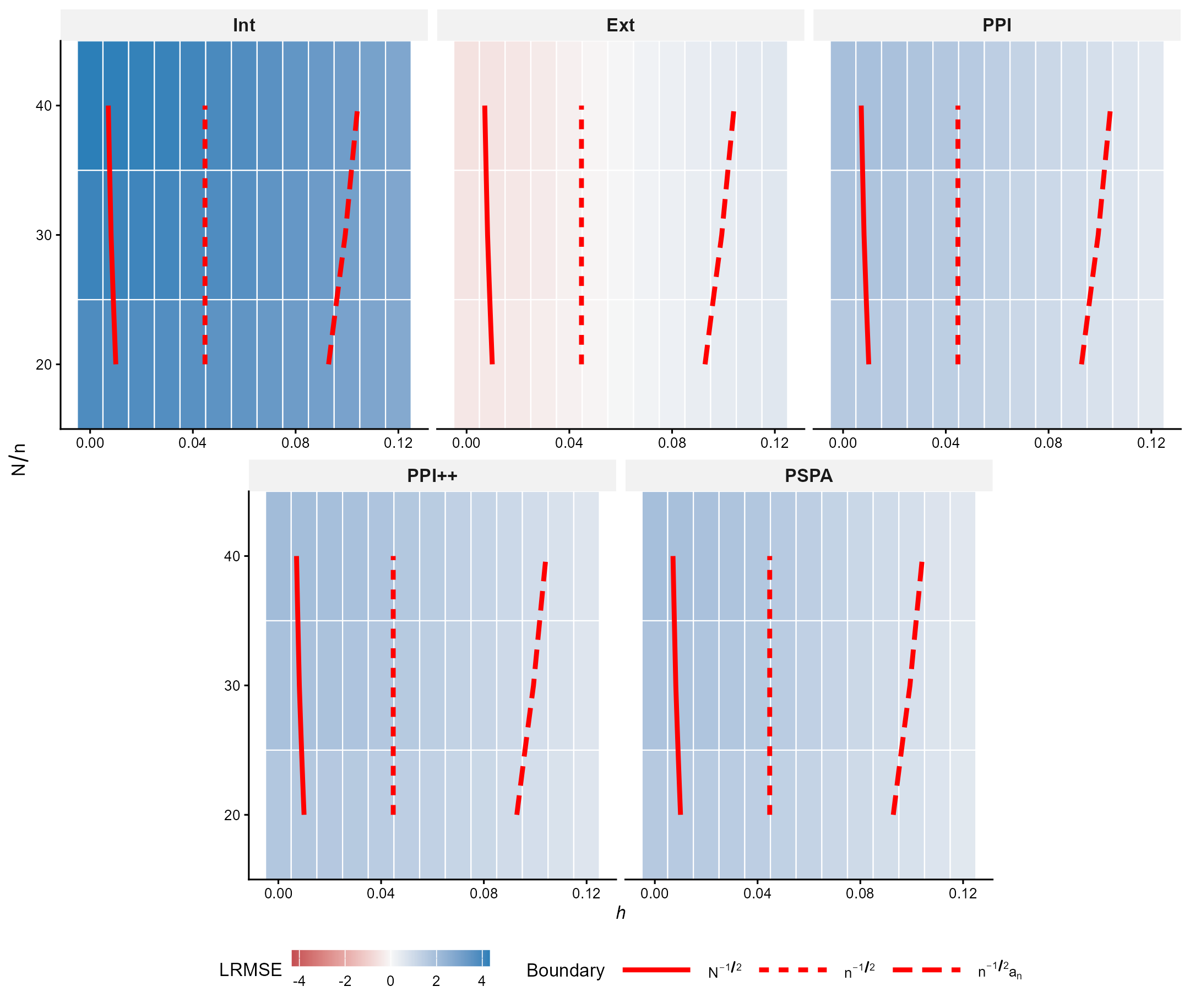}
	\caption{
		Empirical
		vs. Theoretical advantage plot for Example
		\ref{exa:linear}
		under Scenario II. 
		Each block corresponds to a specific $(h,N/n)$ combination and is colored
		according to 
		$
		\mathrm{LRMSE} = \log_2 \frac{\mathrm{MSE}(\text{Competing method})}{\mathrm{MSE}(\text{RAVE})}.
		$
		Blue blocks ($\mathrm{LRMSE}>0$) indicate that RAVE has a lower MSE than
		the competing method, with darker shades representing larger advantages.
		White blocks ($\mathrm{LRMSE}= 0$) indicate that the performance of the two 
		methods is comparable.
		Red blocks ($\mathrm{LRMSE}<0$) indicate that the competing method has a
		lower MSE than RAVE. The five panels respectively compare RAVE vs. Int, RAVE vs. 
		Ext, RAVE vs. PPI, RAVE vs. PPI++, and RAVE vs. PSPA.
		The vertical red lines in each panel mark the three theoretical boundaries identified in Figure \ref{fig:disk}, namely $N^{-1/2}$, $n^{-1/2}$, and $n^{-1/2}a_n$. Since $a_n$ depends on $B_n$, $k$, and $c_3$, the boundary $n^{-1/2}a_n$ is calculated using the corresponding $a_n$ values under Scenario I for each $N$.
	}
	\label{fig:E1:S2:a}
\end{figure}

Further, Figure \ref{fig:E1:S2:a} presents the empirical-theoretical
dominance landscapes across different ratios of external sample size  to  internal study
sample size.
Each block corresponds to a specific $(h,N/n)$ combination, and the color
of each block represents the average log RMSE (LRMSE) across the 256 combinations
of tuning parameters under the specific $(h,N/n)$ combination. 
For each case, we compute
\bse
\mathrm{LRMSE}
=
\log_2
\frac{\mathrm{MSE}(\text{Competing method})}
{\mathrm{MSE}(\text{RAVE})}.
\ese
The block color reflects the value of $\mathrm{LRMSE}$:
blue blocks ($\mathrm{LRMSE}>0$) indicate that RAVE has a lower MSE than
the competing method, with darker shades corresponding to larger advantages;
white blocks ($\mathrm{LRMSE}=0$) indicate comparable performance; and
red blocks ($\mathrm{LRMSE}<0$) indicate that the competing method has a
lower MSE than RAVE.
The five panels compare RAVE with Int, Ext, PPI, PPI++, and PSPA,
respectively.
The vertical red lines in each panel mark the three theoretical boundaries
identified in Figure \ref{fig:disk}, namely
$N^{-1/2}$, $n^{-1/2}$, and $n^{-1/2}a_n$.
Overall, all panels are predominantly blue, indicating that RAVE generally
achieves lower MSEs than the competing methods.
The main exception is the comparison with Ext, where the color approaches
white and may become slightly red when $h$ is extremely small.
This suggests that the advantage of RAVE over Ext is weaker in this regime,
while RAVE maintains a clear MSE advantage over the other competing methods
across most of the considered regions.

\begin{figure}[htbp]
    \centering
    \begin{subfigure}[t]{0.49\textwidth}
        \centering
        \includegraphics[width=\textwidth]
        {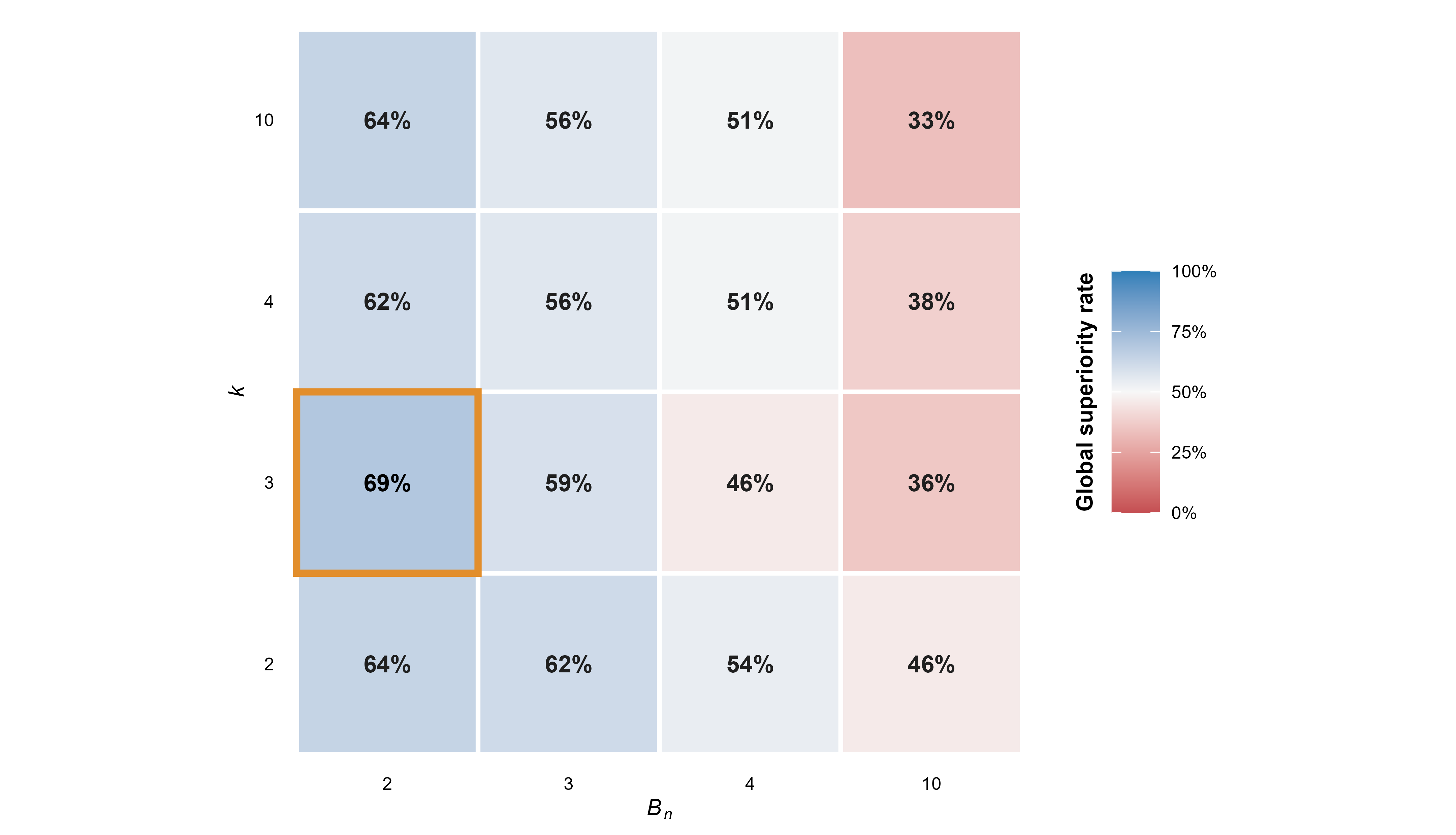}
        \caption{
            Global superiority rate.
        }
        \label{fig:E1:S2:hm}
    \end{subfigure}
    \hfill
    \begin{subfigure}[t]{0.49\textwidth}
        \centering
        \includegraphics[width=\textwidth]
        {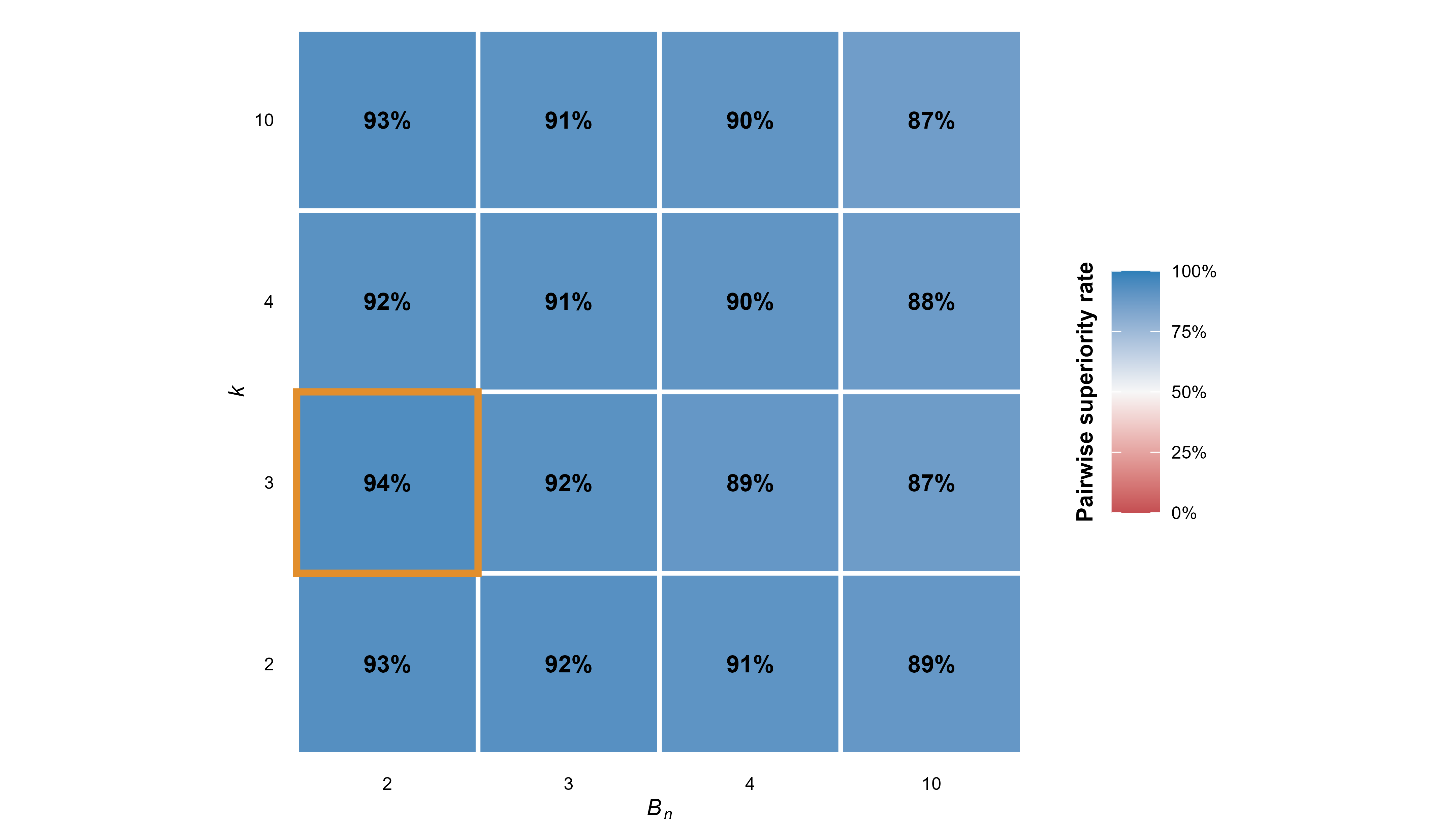}
        \caption{
            Pairwise superiority rate.
        }
        \label{fig:E1:S2:hm:2}
    \end{subfigure}
        \caption{
            Heatmaps of the global and pairwise superiority rates across different
            combinations of $B_n$ and $k$
            for Example \ref{exa:linear} under Scenario II.
            Bluer shades indicate a higher superiority rate,
            whereas redder shades indicate a lower rate.
        }
\end{figure}

In practical applications, we recommend the tuning parameter
choices used in Scenario I. According to our extensive simulation 
studies, although RAVE involves
four tuning 
parameters, 
the final performance
tends to be better for
smaller values of $a_n$ and 
is not sensitive to the
choices of $b_n$.  
Therefore, we present a heatmap in Figure \ref{fig:E1:S2:hm} that 
illustrates the global superiority rate of RAVE relative to all 
competing methods under different combinations of $(B_n, k)$ only.
For this comparison,  
we fix the constant $c_3$ in $a_n$ at $0.1$ 
and set $b_n=0.5$.
Each color block corresponds to a specific pair of $(B_n, k)$ 
values and represents the superiority rate, which is defined as 
the proportion of cases where the MSE of RAVE is the
lowest among 
all competing methods.
Here, the cases encompass different values 
of $h$, $N$. Consequently, the superiority rate 
represents the percentage of instances where RAVE achieves the 
minimum MSE across a total of $13 \times 3  = 39$ 
configurations, which involves 13 values of $h$ we choose and 3
different sample sizes $N$. Note that our choices of $h$
comprehensively cover all four regions, so aggregating the results
across the selected $h$ values provides a representative assessment of
the overall performance of all methods.

A bluer color indicates a higher superiority rate, 
whereas a redder color indicates a lower rate. The orange border 
marks the currently selected working point ($B_n = 2, k = 3$), 
which yields a superiority rate of $69\%$.
Furthermore,
Figure \ref{fig:E1:S2:hm:2} reports the pairwise superiority rate. 
For each configuration, RAVE is compared separately with each of the five
competing methods in terms of MSE. The pairwise superiority rate is the
average proportion of these pairwise comparisons in which RAVE achieves
a lower MSE, calculated across the $39$ configurations.
The results further show that the same parameter configuration
achieves a pairwise superiority rate as high as 94\%.

\begin{table}[h]
	\centering
	\caption{
		Practical regions of $h$ in the simulation studies
		(i.e., the empirical counterpart of the regions shown in Figure \ref{fig:disk}).}\label{tab:sim:reg}
	\begin{threeparttable}
		\renewcommand{\arraystretch}{1.2}
		\begin{tabular}{c c l ll c}
			\toprule[1.5pt]
			$N$ & Region & Requirement for $h$ & Scenario I & Scenario II & \\
			\cmidrule(lr){1-5}
			\multirow{4}{*}{10000}
			& I   & $h \preceq 0.01$ & \multirow{4}{*}{$a_n\approx 2.07$} & \multirowcell{4}{The interval\\ $[1.245,\,26.750]$\\ contains 64\\ candidate values.} & \multirow{12}{*}{$n^{-1/2}\approx 0.045$}
			\\
			& II  & $0.01 \prec h \preceq 0.045$ & & & \\
			& III & $0.045 \prec h \preceq 0.045\cdot a_n$& & & \\
			& IV  & $h \succ 0.045\cdot a_n$&  & & \\
			\cmidrule(lr){1-5}
			\multirow{4}{*}{15000}
			& I   & $h \preceq 0.008$ & \multirow{4}{*}{$a_n\approx 2.22$} & \multirowcell{4}{The interval\\ $[1.270,\,29.603]$\\ contains 64\\ candidate values.} & {}
			\\
			& II  & $0.008 \prec h \preceq 0.045$ & & & \\
			& III & $0.045 \prec h \preceq 0.045\cdot a_n$& & & \\
			& IV  & $h \succ 0.045\cdot a_n$& & & \\
			\cmidrule(lr){1-5}
			\multirow{4}{*}{20000}
			& I   & $h \preceq 0.007$ & \multirow{4}{*}{$a_n\approx 2.33$} & \multirowcell{4}{The interval\\ $[1.289,\,31.811]$\\ contains 64\\ candidate values.} & {}
			\\
			& II  & $0.007 \prec h \preceq 0.045$ & & & \\
			& III & $0.045 \prec h \preceq 0.045\cdot a_n$& & & \\
			& IV  & $h \succ 0.045\cdot a_n$& & & \\
			\bottomrule[1.5pt]
		\end{tabular}
	\end{threeparttable}
\end{table}

\begin{table}[htbp]
	\centering
	\captionsetup{skip=4pt}
	\caption{MSE for Example \ref{exa:linear} under Scenario I.
		Standard errors are reported in parentheses. Values highlighted in light blue denote the minimum, while those highlighted in light green denote the second-smallest value.}
	\label{tab:E1:S1:mse}
	\resizebox{!}{0.4\textheight}{
		\begin{tabular}{cccccccc}
			\toprule[1.5pt]
			\multicolumn{2}{c}{\Gape[3pt]{Settings}} & \multicolumn{6}{c}{\Gape[3pt]{Methods}} \\
			\cmidrule(lr){1-2}\cmidrule(lr){3-8}
			\Gape[3pt]{$h$} & \Gape[3pt]{$N$} & \Gape[3pt]{Int} & \Gape[3pt]{Ext} & \Gape[3pt]{PPI} & \Gape[3pt]{PPI++} & \Gape[3pt]{PSPA} & \Gape[3pt]{RAVE} \\
			\midrule
			& 10000 & 0.0807 (0.0087) & \mincell{0.0037} (0.0004) & 0.0138 (0.0014) & 0.0152 (0.0015) & 0.0140 (0.0014) & \secondmincell{0.0041} (0.0004) \\
			0.00& 15000 & 0.0809 (0.0092) & \mincell{0.0033} (0.0003) & 0.0164 (0.0015) & 0.0166 (0.0016) & 0.0167 (0.0015) & \secondmincell{0.0036} (0.0004) \\
			& 20000 & 0.0854 (0.0079) & \mincell{0.0028} (0.0003) & 0.0183 (0.0017) & 0.0191 (0.0020) & 0.0178 (0.0018) & \secondmincell{0.0040} (0.0004) \\
			\midrule
			& 10000 & 0.0834 (0.0076) & \mincell{0.0043} (0.0004) & 0.0184 (0.0024) & 0.0202 (0.0025) & 0.0182 (0.0023) & \secondmincell{0.0052} (0.0007) \\
			0.01& 15000 & 0.0981 (0.0102) & \mincell{0.0031} (0.0003) & 0.0171 (0.0020) & 0.0189 (0.0020) & 0.0173 (0.0020) & \secondmincell{0.0036} (0.0004) \\
			& 20000 & 0.0738 (0.0072) & \mincell{0.0030} (0.0003) & 0.0172 (0.0019) & 0.0175 (0.0019) & 0.0174 (0.0019) & \secondmincell{0.0037} (0.0004) \\
			\midrule
			& 10000 & 0.0804 (0.0082) & \mincell{0.0061} (0.0006) & 0.0199 (0.0024) & 0.0211 (0.0026) & 0.0203 (0.0025) & \secondmincell{0.0065} (0.0007) \\
			0.02& 15000 & 0.0659 (0.0070) & \mincell{0.0037} (0.0004) & 0.0142 (0.0014) & 0.0146 (0.0015) & 0.0143 (0.0015) & \secondmincell{0.0041} (0.0005) \\
			& 20000 & 0.0867 (0.0081) & \mincell{0.0036} (0.0003) & 0.0169 (0.0018) & 0.0192 (0.0020) & 0.0167 (0.0018) & \secondmincell{0.0038} (0.0004) \\
			\midrule
			& 10000 & 0.0792 (0.0078) & \mincell{0.0050} (0.0005) & 0.0183 (0.0020) & 0.0196 (0.0020) & 0.0185 (0.0020) & \secondmincell{0.0052} (0.0005) \\
			0.03& 15000 & 0.0888 (0.0097) & \mincell{0.0045} (0.0004) & 0.0197 (0.0019) & 0.0212 (0.0020) & 0.0200 (0.0020) & \secondmincell{0.0056} (0.0006) \\
			& 20000 & 0.0761 (0.0079) & \secondmincell{0.0038} (0.0004) & 0.0128 (0.0014) & 0.0143 (0.0014) & 0.0128 (0.0014) & \mincell{0.0034} (0.0004) \\
			\midrule
			& 10000 & 0.0698 (0.0061) & \secondmincell{0.0058} (0.0005) & 0.0153 (0.0015) & 0.0158 (0.0015) & 0.0151 (0.0014) & \mincell{0.0058} (0.0006) \\
			0.04& 15000 & 0.0933 (0.0109) & \mincell{0.0042} (0.0004) & 0.0173 (0.0022) & 0.0196 (0.0024) & 0.0179 (0.0023) & \secondmincell{0.0046} (0.0006) \\
			& 20000 & 0.0846 (0.0094) & \mincell{0.0045} (0.0003) & 0.0166 (0.0018) & 0.0178 (0.0018) & 0.0163 (0.0018) & \secondmincell{0.0050} (0.0005) \\
			\midrule
			& 10000 & 0.0855 (0.0092) & \secondmincell{0.0068} (0.0008) & 0.0179 (0.0018) & 0.0198 (0.0022) & 0.0178 (0.0018) & \mincell{0.0065} (0.0006) \\
			0.05& 15000 & 0.0863 (0.0098) & \secondmincell{0.0052} (0.0004) & 0.0163 (0.0021) & 0.0176 (0.0022) & 0.0166 (0.0024) & \mincell{0.0047} (0.0005) \\
			& 20000 & 0.0836 (0.0118) & \secondmincell{0.0053} (0.0006) & 0.0176 (0.0016) & 0.0186 (0.0017) & 0.0177 (0.0016) & \mincell{0.0049} (0.0006) \\
			\midrule
			& 10000 & 0.0736 (0.0071) & \secondmincell{0.0084} (0.0007) & 0.0168 (0.0016) & 0.0176 (0.0016) & 0.0174 (0.0017) & \mincell{0.0073} (0.0006) \\
			0.06& 15000 & 0.0853 (0.0094) & \secondmincell{0.0073} (0.0007) & 0.0187 (0.0020) & 0.0194 (0.0021) & 0.0190 (0.0020) & \mincell{0.0065} (0.0007) \\
			& 20000 & 0.0898 (0.0088) & \secondmincell{0.0065} (0.0006) & 0.0173 (0.0016) & 0.0183 (0.0016) & 0.0177 (0.0017) & \mincell{0.0060} (0.0006) \\
			\midrule
			& 10000 & 0.0821 (0.0090) & \secondmincell{0.0092} (0.0007) & 0.0217 (0.0020) & 0.0235 (0.0024) & 0.0218 (0.0021) & \mincell{0.0081} (0.0008) \\
			0.07& 15000 & 0.0820 (0.0097) & \secondmincell{0.0072} (0.0006) & 0.0161 (0.0017) & 0.0172 (0.0018) & 0.0160 (0.0018) & \mincell{0.0060} (0.0005) \\
			& 20000 & 0.0692 (0.0090) & \secondmincell{0.0084} (0.0007) & 0.0191 (0.0017) & 0.0199 (0.0019) & 0.0187 (0.0016) & \mincell{0.0073} (0.0007) \\
			\midrule
			& 10000 & 0.0924 (0.0102) & \secondmincell{0.0106} (0.0008) & 0.0145 (0.0016) & 0.0169 (0.0019) & 0.0147 (0.0016) & \mincell{0.0075} (0.0006) \\
			0.08& 15000 & 0.1051 (0.0127) & \secondmincell{0.0101} (0.0007) & 0.0168 (0.0016) & 0.0173 (0.0017) & 0.0167 (0.0017) & \mincell{0.0071} (0.0006) \\
			& 20000 & 0.1004 (0.0113) & \secondmincell{0.0085} (0.0006) & 0.0170 (0.0022) & 0.0183 (0.0023) & 0.0174 (0.0022) & \mincell{0.0067} (0.0006) \\
			\midrule
			& 10000 & 0.0800 (0.0091) & \secondmincell{0.0126} (0.0010) & 0.0179 (0.0019) & 0.0199 (0.0021) & 0.0180 (0.0019) & \mincell{0.0098} (0.0009) \\
			0.09& 15000 & 0.0695 (0.0076) & \secondmincell{0.0116} (0.0009) & 0.0162 (0.0014) & 0.0175 (0.0016) & 0.0168 (0.0016) & \mincell{0.0092} (0.0008) \\
			& 20000 & 0.0906 (0.0090) & \secondmincell{0.0109} (0.0008) & 0.0145 (0.0012) & 0.0152 (0.0013) & 0.0149 (0.0013) & \mincell{0.0078} (0.0007) \\
			\midrule
			& 10000 & 0.0764 (0.0089) & \secondmincell{0.0143} (0.0011) & 0.0172 (0.0021) & 0.0172 (0.0021) & 0.0178 (0.0024) & \mincell{0.0101} (0.0008) \\
			0.10& 15000 & 0.0765 (0.0086) & \secondmincell{0.0141} (0.0009) & 0.0149 (0.0013) & 0.0156 (0.0013) & 0.0152 (0.0014) & \mincell{0.0101} (0.0009) \\
			& 20000 & 0.0716 (0.0084) & \secondmincell{0.0135} (0.0008) & 0.0188 (0.0022) & 0.0193 (0.0023) & 0.0187 (0.0021) & \mincell{0.0100} (0.0008) \\
			\midrule
			& 10000 & 0.0797 (0.0079) & \secondmincell{0.0164} (0.0012) & 0.0184 (0.0021) & 0.0195 (0.0022) & 0.0186 (0.0021) & \mincell{0.0115} (0.0010) \\
			0.11& 15000 & 0.0822 (0.0082) & \secondmincell{0.0146} (0.0009) & 0.0154 (0.0017) & 0.0161 (0.0017) & 0.0158 (0.0019) & \mincell{0.0091} (0.0007) \\
			& 20000 & 0.0783 (0.0070) & 0.0162 (0.0010) & 0.0133 (0.0014) & 0.0149 (0.0017) & \secondmincell{0.0128} (0.0014) & \mincell{0.0097} (0.0007) \\
			\midrule
			& 10000 & 0.0887 (0.0083) & \secondmincell{0.0181} (0.0013) & 0.0192 (0.0018) & 0.0205 (0.0019) & 0.0199 (0.0020) & \mincell{0.0107} (0.0009) \\
			0.12& 15000 & 0.0856 (0.0085) & \secondmincell{0.0175} (0.0009) & 0.0181 (0.0021) & 0.0193 (0.0022) & 0.0181 (0.0021) & \mincell{0.0113} (0.0008) \\
			& 20000 & 0.0897 (0.0096) & 0.0175 (0.0010) & 0.0166 (0.0019) & 0.0188 (0.0022) & \secondmincell{0.0164} (0.0019) & \mincell{0.0119} (0.0010) \\
			\bottomrule[1.5pt]
		\end{tabular}
	}
	
\end{table}

\begin{table}[htbp]
	\centering
	\captionsetup{skip=2pt}
	\caption{
		\textbf{MSE superiority rate (\%).}
		Proportion of cases in which RAVE achieves a lower MSE than
		the competing method for Example \ref{exa:linear} under Scenario II,
		across different values of $h$.}
	\label{tab:E1:S2:mse}
	\centering
	\begin{tabular}[t]{cccccc}
		\toprule[1.5pt]
		\Gape[2pt]{$h$} & \Gape[2pt]{vs. Int} & \Gape[2pt]{vs. Ext} & \Gape[2pt]{vs. PPI} & \Gape[2pt]{vs. PPI+} & \Gape[2pt]{vs. PSPA} \\
		\midrule
		0.00 & 100 & 3.52 & 100.00 & 100.00 & 100.00\\
		0.01 & 100 & 4.56 & 100.00 & 100.00 & 100.00\\
		0.02 & 100 & 5.99 & 100.00 & 100.00 & 100.00\\
		0.03 & 100 & 10.68 & 100.00 & 100.00 & 100.00\\
		0.04 & 100 & 26.82 & 100.00 & 100.00 & 100.00\\
		
		0.05 & 100 & 49.74 & 100.00 & 100.00 & 100.00\\
		0.06 & 100 & 71.35 & 100.00 & 100.00 & 100.00\\
		0.07 & 100 & 85.29 & 100.00 & 100.00 & 100.00\\
		0.08 & 100 & 92.19 & 100.00 & 100.00 & 100.00\\
		0.09 & 100 & 98.31 & 100.00 & 100.00 & 100.00\\
		
		0.10 & 100 & 99.87 & 100.00 & 100.00 & 100.00\\
		0.11 & 100 & 100.00 & 100.00 & 100.00 & 100.00\\
		0.12 & 100 & 100.00 & 99.09 & 99.61 & 99.22\\
		\bottomrule[1.5pt]
	\end{tabular}
\end{table}

\section{Real Data Application}\label{sec:real}

We illustrate the finite-sample performance of RAVE in estimating
regression coefficients using two real-world datasets, the
 Los Angeles homeless dataset and
the community survey dataset
for California. As a secondary assessment, we also evaluate prediction
from the fitted models. 
This section presents the
analysis of homeless dataset. The analysis
results on community survey dataset can be found in 
Supplementary Material \ref{sec:real:log}.


The
Los Angeles homeless dataset, denoted by \texttt{HomelessData},
contains observations from 2,054 census tracts in Los Angeles
County. The response variable is the total number of homeless
individuals in each tract (\texttt{Total}). Among the 2,054
observations, 509 have observed responses, whereas the
responses are missing for the remaining 1,545 observations.

Following \cite{zhang2019semi},  we consider seven covariates: the
percentage of land used 
for commercial purposes ($X_1$), the percentage of land used for
industrial purposes ($X_2$), median household income ($X_3$), the percentage
of the population belonging to minority groups ($X_4$), the percentage
of owner-occupied housing units ($X_5$), the percentage of vacant
housing units ($X_6$), and the percentage of land used for residential
purposes ($X_7$). We consider the following linear regression model:
\be\label{eq:real:lin}
Y=\X\trans\bb+\varepsilon,
\ee
where
$Y$ denotes \texttt{Total},
$\X=(1,X_{1},\ldots,X_{7})\trans$
is the covariate vector including the intercept
and the seven covariates, and
$\bb=(\beta_0,\ldots,\beta_7)\trans$ is the corresponding 
coefficient
vector to be estimated.

To construct a reference coefficient vector, we first fit
a random forest model and an XGBoost model separately using
all 509 observations with observed responses. Each fitted model is
then used to predict the missing responses for the remaining
1,545 observations. We impute the missing responses by taking
the average of the predictions
from the two models, while
retaining the 509 observed responses unchanged. We then fit
model \eqref{eq:real:lin} using all 2,054 observations
with the completed responses and denote the resulting
least squares estimate by $\bb_{\mathrm{ref}}$.
This reference coefficient vector is used solely for evaluating parameter estimation errors.

We first conduct experiments to evaluate parameter estimation. Specifically, 
in each replication, we randomly select 200 observations
from the 509 labeled observations to pre-train the XGBoost model
used for generating pseudo-labels. The remaining 309 labeled
observations, together with all 1,545 originally unlabeled
observations, are used for parameter estimation.

We compare six methods: Int, Ext, PPI, PPI++, PSPA, and
RAVE. The tuning parameters of RAVE are fixed at
$
(B_n,k,c_3,b_n)=(2,3,1,0.5).
$
Let $\wh{\bb}^{(r)}$ denote the coefficient
estimator in the $r$th 
replication. Taking the fixed reference coefficient vector
$\bm{\beta}_{\mathrm{ref}}$ as the ground truth, 
we calculate
the componentwise
empirical MSEs:
\bse
\mathrm{MSE}_j
=
\frac{1}{R}\sum_{r=1}^{R}
\left(
\wh{\beta}_j^{(r)}
-\beta_{\mathrm{ref},j}
\right)^2,
\quad j=0,1,\ldots,7,
\ese
where $\wh{\beta}_j^{(r)}$ and 
$\beta_{\mathrm{ref},j}$ denote the 
$j$th component
of $\wh{\bb}^{(r)}$ and $\bb_{\mathrm{ref}}$, respectively.
The total MSE is defined as the sum of the componentwise  
MSEs:
\bse
\mathrm{MSE}_{\mathrm{total}}
=
\sum_{j=0}^7\mathrm{MSE}_j.
\ese

We report the total MSE and componentwise MSEs of the
coefficient estimators in Table \ref{tab:real:linear:1}.
The results show that RAVE achieves smaller MSEs than the
supervised benchmark and several state-of-the-art methods,
demonstrating its superior coefficient estimation performance.

\begin{table}[H]
	\newcommand{\val}[2]{\raisebox{\dimexpr .5ex-.5\height\relax}{\shortstack{#1\\(#2)}}}
	\newcommand{\win}[2]{\raisebox{\dimexpr .5ex-.5\height\relax}{\shortstack{\textbf{\boldmath #1}\\(#2)}}}
	
	\centering\scriptsize\renewcommand{\arraystretch}{1.6}\setlength{\tabcolsep}{4pt}
	\caption{MSEs of the estimated regression coefficients on the homeless dataset.
		The smallest MSE in each column is highlighted in bold.
		Standard errors are reported in parentheses.}\label{tab:real:linear:1}
	\resizebox{\textwidth}{!}{%
		\begin{tabular}{cccccccccc}
			\toprule
			Method & $\mathrm{MSE}_{\rm total}$ & $\mathrm{MSE}_{0}$ & $\mathrm{MSE}_{1}$ & $\mathrm{MSE}_{2}$ & $\mathrm{MSE}_{3}$ & $\mathrm{MSE}_{4}$ & $\mathrm{MSE}_{5}$ & $\mathrm{MSE}_{6}$ & $\mathrm{MSE}_{7}$ \\
			\midrule
			Int & \val{305.8350}{41.9050} & \val{302.7280}{41.7420} & \val{0.1568}{0.0188} & \val{0.2795}{0.0265} & \val{$1.5370\times10^{-8}$}{$2.4940\times10^{-9}$} & \val{0.0146}{0.0019} & \val{0.0370}{0.0041} & \val{2.6100}{0.4460} & \val{0.0085}{0.0011} \\
			Ext & \val{293.9310}{67.8700} & \val{291.3350}{67.8780} & \val{0.2767}{0.0417} & \val{0.3683}{0.0365} & \val{$2.5310\times10^{-8}$}{$3.1530\times10^{-9}$} & \val{0.0150}{0.0020} & \val{0.0359}{0.0048} & \val{1.8790}{0.2252} & \val{0.0210}{0.0030} \\
			PPI & \val{1366.3570}{331.7050} & \val{1362.6230}{331.4580} & \val{0.2392}{0.0279} & \val{0.3272}{0.0498} & \val{$6.6800\times10^{-8}$}{$1.2640\times10^{-8}$} & \val{0.0934}{0.0181} & \val{0.0751}{0.0095} & \val{2.9400}{0.4645} & \val{0.0589}{0.0124} \\
			PPI++ & \val{321.8470}{50.5730} & \val{319.0160}{50.4270} & \val{0.1545}{0.0182} & \val{0.2568}{0.0256} & \val{$2.0660\times10^{-8}$}{$3.4440\times10^{-9}$} & \val{0.0203}{0.0027} & \val{0.0368}{0.0040} & \val{2.3520}{0.4266} & \val{0.0107}{0.0017} \\
			PSPA & \val{351.0710}{54.2040} & \val{348.3720}{53.9690} & \val{0.1563}{0.0184} & \val{0.2620}{0.0262} & \val{$1.4830\times10^{-8}$}{$2.2440\times10^{-9}$} & \val{0.0167}{0.0023} & \val{0.0389}{0.0040} & \val{2.2120}{0.4256} & \val{0.0131}{0.0020} \\
			RAVE & \win{166.1910}{24.8500} & \win{164.6860}{24.8000} & \win{0.0590}{0.0082} & \win{0.0719}{0.0110} & \win{$8.5180\times10^{-9}$}{$1.2270\times10^{-9}$} & \win{0.0051}{0.0007} & \win{0.0125}{0.0016} & \win{1.3500}{0.1722} & \win{0.0067}{0.0008} \\
			\bottomrule
	\end{tabular}}
\end{table}

We further conduct some experiments for prediction, where we first
randomly select 200 of the 509 labeled observations
as a fixed pre-training set and use them to train XGBoost
for pseudo-label generation. This pre-training step is
performed only once, and the resulting pseudo-labels are
held fixed across replications. The remaining 309 labeled
observations are used for subsequent sample splitting.
In each replication, these 309 observations are randomly
divided into a labeled training set and an independent
labeled test set. We consider four training-set proportions:
70\%, 75\%, 80\%, and 85\%, resulting in different training
and test set sample sizes. The true responses in
the test set are used only for evaluating prediction errors.
All 1,545 observations with originally missing responses
are retained as the unlabeled set, which remains unchanged
across replications.

We consider the same methods and use the same tuning parameters for
RAVE as in the experiments for parameter estimation.
The empirical  
mean
squared
prediction  error (MSPE) is
defined as
\bse
\mathrm{MSPE}
=
\frac{1}{Rn_{\rm test}}\sum_{r=1}^{R}
\sum_{i=1}^{n_{\rm test}}
\left(
Y_i^{(r)}-\wh{Y}_{i}^{(r)}
\right)^2,
\ese
where $Y_i^{(r)}$ and $\wh{Y}_{i}^{(r)}$ denote the true response and the predicted response
for the $i$th observation in the test set of the $r$th
replication,
respectively. The test-set sample size $n_{\mathrm{test}}$
varies with the training-set proportion.
All numerical results are based on $R=100$ replications.

The prediction results are summarized in Table
\ref{tab:real:linear:2}. RAVE consistently achieves the
lowest MSPE across different sample splitting ratios. 
Notably, the relatively large magnitudes of the reported
values are primarily attributable to the scale of the
response variable. 
Although our method is developed primarily for parameter estimation,
these results also suggest favorable empirical prediction performance
of the resulting fitted model.

\begin{table}[H]
	\newcommand{\val}[2]{#1\,(#2)}
	\newcommand{\win}[2]{\textbf{\boldmath #1}\,(#2)}
	
	\centering\footnotesize\renewcommand{\arraystretch}{1.15}\setlength{\tabcolsep}{6pt}
	\caption{
		Prediction performance in terms of MSPE on the homeless dataset. The smallest MSPE in each column is highlighted in bold. 
		Standard errors are reported in parentheses.}\label{tab:real:linear:2}
	\resizebox{\textwidth}{!}{%
		\begin{tabular}{ccccc}
			\toprule
			Method & 70\% & 75\% & 80\% & 85\% \\
			\midrule
			Int   & \val{8447.4380}{387.2020} & \val{9422.5810}{535.6130} & \val{8127.0570}{552.6020} & \val{8631.1420}{792.6370} \\
			Ext   & \val{8332.4680}{427.1590} & \val{9419.2500}{586.0320} & \val{8110.2710}{602.3770} & \val{8528.8700}{857.8160} \\
			PPI   & \val{8372.4110}{407.6280} & \val{9421.6040}{559.6980} & \val{8141.5430}{574.9150} & \val{8586.9220}{816.3650} \\
			PPI++ & \val{8430.5380}{391.4770} & \val{9431.2300}{543.8660} & \val{8112.1910}{558.7730} & \val{8624.2960}{800.0480} \\
			PSPA  & \val{8533.0100}{376.5900} & \val{9541.2210}{525.4740} & \val{8264.0930}{540.7290} & \val{8785.1580}{782.0490} \\
			RAVE  & \win{8135.9800}{407.2710} & \win{9172.5060}{554.7690} & \win{7919.1000}{573.8270} & \win{8372.4140}{820.3420} \\
			\bottomrule
	\end{tabular}}
\end{table}

\section{Discussion}\label{sec:dis}

We have proposed RAVE, a method that combines information from
internal data, external data, and a pre-trained generator to estimate
a parameter of interest. Whereas existing methods
primarily seek to reduce asymptotic variance while
retaining the conventional $n^{-1/2}$ convergence rate, with $n$
denoting the internal sample size, RAVE seeks to improve the
convergence rate itself when the generator is sufficiently reliable.
When the generator is less reliable, RAVE retains the conventional $n^{-1/2}$ rate under the conditions established in our theoretical analysis.

The potential gains in convergence rate come with tradeoffs. In Region
IV, RAVE has the same convergence rate as PPI-type methods but does
not necessarily improve asymptotic efficiency. Indeed, Theorem
\ref{thm:mse-h-large} shows that its asymptotic mean squared error can
exceed the asymptotic variance of
the estimator based solely on labeled internal data.
Thus, the faster rates attainable by RAVE in Regions I and II do not imply an efficiency advantage in every regime.

An interesting phenomenon arises in Region III, where the convergence
guarantees established for the other regions do not apply. This
behavior is reminiscent of superefficiency: improved performance in
some settings may be accompanied by deterioration in others. Classical
efficiency theory precludes uniformly faster-than-$n^{-1/2}$
convergence for regular estimators in standard models with $n$ labeled
observations and nonzero information bounds \citep[Chapter
8]{vaart1998asymptotic}, thus the occurrence of a region without
$n^{-1/2}$ convergence rate such as Region III is
unavoidable. 
As discussed in Remark \ref{rem:k-special-case}, this construction is
closely related to the modified Hodges--Lehmann estimator. RAVE can
therefore exploit sufficiently accurate external information to attain
faster rates in Regions I and II, but these gains do not extend
uniformly across all regimes.

\bibliographystyle{agsm}
\bibliography{reference}
\end{document}